\documentclass{ieeeaccess}
\usepackage{cite}
\usepackage{amsmath,amssymb,amsfonts}
\usepackage{amsthm}

\usepackage{algorithm}
\usepackage{algorithmic}

\usepackage{booktabs}
\usepackage{multirow}
\usepackage{makecell}

\usepackage{graphicx}
\usepackage{textcomp}
\usepackage{booktabs}

\newtheorem{proposition}{Proposition}
\newtheorem{lemma}{Lemma}
\newtheorem{theorem}{Theorem}
\usepackage{balance}
\usepackage{placeins} 
\usepackage{url}

\makeatletter

\newif\if@biographyTOCentrynotmade
\@biographyTOCentrynotmadetrue
\makeatother

\usepackage{bm}
\def\BibTeX{{\rm B\kern-.05em{\sc i\kern-.025em b}\kern-.08em
		T\kern-.1667em\lower.7ex\hbox{E}\kern-.125emX}}

\begin{document}
    \makeatletter
    \providecommand{\@doi}{}
    \makeatother
    \bstctlcite{IEEEexample:BSTcontrol}
	% \history{Date of publication xxxx 00, 0000, date of current version xxxx 00, 0000.}
	% \doi{10.1109/ACCESS.2024.0429000}
	
	\title{Exact approaches for Radio mean labeling: ILP and SAT}
	\author{
		% \uppercase{Huong Vu Thanh }\orcidicon{0009-0001-4790-4483}\authorrefmark{1,2}, 
    	\uppercase{Huong Vu Thanh }\authorrefmark{1,2}, 
		\uppercase{Duong Nguyen Tung}\authorrefmark{1},
		\uppercase{Thuan Truong Ninh}\authorrefmark{1},
        AND \uppercase{Khanh To Van}\authorrefmark{1}}
		% AND \uppercase{Khanh To Van}\orcidicon{0009-0008-1907-7848}\authorrefmark{1}}
	
	\address[1]{VNU University of Engineering and Technology, Hanoi, Vietnam (e-mail:25028017@vnu.edu.vn, 24020106@vnu.edu.vn, thuantn@vnu.edu.vn, khanhtv@vnu.edu.vn) }
	\address[2]{Vietnam Maritime University, Hai Phong, Vietnam}
	
	\markboth
	{Author Huong Vu \headeretal: Exact approaches for Radio mean labeling: ILP and SAT}
	{Author Huong Vu \headeretal: Exact approaches for Radio mean labeling: ILP and SAT}
	\corresp{Corresponding author: Khanh To Van (e-mail: khanhtv@vnu.edu.vn).}

	\begin{abstract}
		A radio mean labeling of a connected graph $G$ is an injective function $h: V(G) \to \mathbb{N}$ such that for every pair of distinct vertices $x, y$, $\lceil \frac{h(x) + h(y)}{2} \rceil \ge \mathrm{diam}(G) + 1 - d(x, y)$, and $rmn(G)$, the radio mean number, is the minimum span of such a labeling. 
        Existing studies have mainly focused on analytical bounds, constructive algorithms, and integer programming formulations, whereas the optimality of reported values for the Radio Mean Labeling Problem has not yet been systematically established or computationally certified, even for fundamental graph families such as paths and cycles.
        In this paper, we develop an exact computational framework for the radio mean labeling problem based on integer linear programming (ILP) and Boolean satisfiability (SAT).
        In particular, we develop an improved ILP formulation that is more accurate than the ILP formulation proposed in previous work. For the SAT approach, we develop exact encodings together with symmetry-breaking constraints and an incremental search strategy.
        We evaluate the proposed methods on paths and cycles of orders up to 50 and compare them with existing results and those obtained by well-established commercial ILP solvers, CPLEX and Gurobi. 
        The experiments demonstrate that the proposed approaches establish the optimality of previously investigated results and extend their exact verification to paths and cycles of orders up to 50. In addition, we obtain 7 new optimal values for cycles and 9 for paths, further extending the known computational results for the Radio Mean Labeling Problem. These results extend the existing computational results for the Radio Mean Labeling Problem and establish new benchmark values for future research.		
	\end{abstract}
	
	\titlepgskip=-21pt
	\maketitle
	\section{Introduction}
	\label{sec:introduction}
	The channel assignment problem, first formulated by Hale \cite{hale1980frequency}, asks how to assign frequencies to transmitters so that interference between nearby stations is minimized while limiting the span of frequencies used. Hale showed this can be modeled as a graph-labeling problem: vertices represent transmitters, and a labeling with non negative integers must satisfy separation constraints that grow as inter-vertex distance decreases. Chartrand \textit{et al.} \cite{chartrand2001} formalized this as \emph{radio labeling}, requiring the label difference between any two vertices to be at least $\mathrm{diam}(G)+1-d(u,v)$, with the \emph{radio number} $rn(G)$ as the minimum such span. Radio-type labelings have since been studied for many graph families, including generalized shadow-path networks \cite{noureldeen2025upper} and coronas of paths and cycles \cite{pk2020radio}.
	Ponraj \textit{et al.} \cite{ponraj2015} introduced \emph{radio mean labeling}, replacing the difference constraint with one on the ceiling of the arithmetic mean $\lceil (h(u)+h(v))/2 \rceil$, closely related variants replace this with a geometric or quadratic mean \cite{ramesh2016},\cite{badr2022novel}.
	
	Beyond channel assignment, radio mean labeling problems have also been applied in cryptographic key generation. A labeling $h$ of a private graph $G$ is treated as a shared secret, with the label sequence or values derived from it seeding a symmetric key, so that recovering the key requires solving the underlying NP-hard labeling problem \cite{saraswathi2021application,saraswathi2021radio,meera2024key,eldeen2025graph}. This gives a motivation for computing exactly $rmn(G)$ that a scheme built on an \emph{unproven} upper bound offers no real security guarantee, since an attacker only needs \emph{some} labeling of the claimed span, not the true minimum.
	
	Determining the exact value $rmn(G)$ for a general graph is widely treated as computationally hard in the literature, by analogy with the closely related radio labeling and radio $k$-labeling problems, for which NP-hardness is established; to our knowledge, a dedicated NP-hardness proof specifically for radio mean labeling has not appeared in the literature, and we do not claim one here, leaving a formal hardness result for future work. Consequently, the literature mostly offers \emph{upper bounds} from greedy or metaheuristic algorithms, or closed-form \emph{exact} values for a few restricted families such as paths, cycles, diameter-three graphs, and networks built from cycles, wheels, or complete graphs \cite{ponraj2015,ramesh2016,sunitha2017,saraswathi2025algorithm}. 
	However, no existing method for radio mean labeling produces a certificate of optimality. 
	
	Boolean satisfiability (SAT) solving is a natural candidate for closing this gap. Modern conflict-driven clause-learning (CDCL) solvers routinely solve combinatorial optimization and constraint-satisfaction instances with millions of variables, and, unlike purely combinatorial constructions, a SAT solver's output for an unsatisfiable instance is itself a \emph{certificate}, proving that no labeling of span $k-1$ exists, together with an explicit labeling of span $k$, jointly certify that $rmn(G)=k$. SAT-based methods  have been used successfully for a wide range of graph-labeling, coloring, and combinatorial-design problems where the natural variables are integer valued and ordered \cite{tamura2009compiling}.
	
	In this paper, we formulate the radio mean labeling problem as an exact combinatorial optimization problem and solving it to certified optimality using both integer linear programming and Boolean satisfiability (SAT). Our approach follows the methodology we previously validated on the related radio $k$-labeling problem, and our contributions are as follows:
	\begin{itemize}
		\item An ILP model for the radio mean number based on position-indicator variables $x_{v,l}$ (Section~\ref{subsec:ilp}).
		\item A \emph{Basic SAT encoding} (Section~\ref{subsec:simp}) obtained by translating the ILP model of Section~\ref{subsec:ilp} clause-by-clause into CNF, and a more compact encoding that reduces the number of literals and clauses required by one full order of the target span $k$ (Section~\ref{subsec:proposed}).
		\item Symmetry-breaking constraints for cycle and path graphs, together with a proof that these constraints preserve the optimal value $rmn(G)$ via an orbit argument under the automorphism group of $G$ (Section~\ref{subsec:sym}).
		\item An incremental SAT search strategy that reuses learned clauses across candidate spans within a single persistent solver instance (Section~\ref{subsec:search}).
	\end{itemize}
	
	The remainder of the paper is organized as follows. Section~\ref{sec:preliminaries} gives formal definitions, presents our ILP model, and reviews related work. Section~\ref{sec:encoding} presents the SAT encodings, symmetry breaking, and the incremental search strategy. Section~\ref{sec:experiments} describes the experimental setup, Section~\ref{sec:results} reports and discusses the results, and Section~\ref{sec:conclusion} concludes the paper.

	\section{Preliminaries and Related Work}
	\label{sec:preliminaries}
	
	Let $G=(V,E)$ be a connected simple graph with vertex set
	$V(G)=\{v_1,\ldots,v_n\}$, $n=|V(G)|$. For $u,v\in V(G)$, $d(u,v)$ denotes
	the length of a shortest $(u,v)$-path, and
	$\mathrm{diam}(G)=\max_{u,v\in V(G)} d(u,v)$ is the diameter of $G$.
	
	Ponraj~\emph{et al.}~\cite{ponraj2015} introduced radio mean labelings as
	follows. An injective function $h:V(G)\to\mathbb{N}$ is a \emph{radio mean
		labeling} of $G$ if
	\begin{equation}
		\left\lceil\frac{h(u)+h(v)}{2}\right\rceil \geq
		\mathrm{diam}(G)+1-d(u,v), \forall\, u,v\in V(G),\ u \ne v.
		\label{eq:radio-mean-condition}
	\end{equation}
	Injectivity of $h$ is required by definition, but $h$ need not be surjective onto $\{1,\dots,\mathrm{span}(h)\}$. The \emph{span} of a labeling $h$ is $\mathrm{span}(h) = \max_{v\in V(G)} h(v)$, and the \emph{radio mean number} of $G$, denoted $rmn(G)$, is the minimum span over all radio mean labelings of $G$~\cite{ponraj2015}.
	
	For $u,v\in V(G)$, since the right-hand side of \eqref{eq:radio-mean-condition} is always an integer, \eqref{eq:radio-mean-condition} is equivalent to the linear
	inequality
	\begin{equation}
		h(u)+h(v) \ge 2\big(\mathrm{diam}(G)-d(u,v)\big)+1, \forall u\ne v.
		\label{eq:rmn-linear}
	\end{equation}
	We denote
	\begin{equation}
		H(u,v) = 2\big(\mathrm{diam}(G)-d(u,v)\big)+1,
		\label{eq:H-def}
	\end{equation}
	so that \eqref{eq:rmn-linear} becomes $h(u)+h(v)\ge H(u,v)$; this
	reformulation is the basis for both the ILP model (Section~\ref{subsec:ilp})
	and the SAT encodings (Section~\ref{sec:encoding}).

	\subsection{ILP model}
	\label{subsec:ilp}
	
	We use an ILP model with binary variables $x_{v,l}\in\{0,1\}$ for 
	$v\in V(G)$ and $l\in\{1,\ldots,\mathrm{UB}\}$, 
	where $x_{v,l}=1$ if and only if vertex $v$ receives label $l$, and $\mathrm{UB}$ is a valid initial upper bound on $rmn(G)$ e.g.\ the closed-form bound
	$\mathrm{UB}=n+\mathrm{diam}(G)-1$ 
	used throughout this paper, so the model below is always feasible. Recall $H(u,v)$ from \eqref{eq:H-def}:
	\begin{align}
		\min \quad & l_{\max} \tag{Objective}\label{eq:ilp-objective}\\
		\text{s.t.} \quad
		& \sum_{l=1}^{\mathrm{UB}} x_{v,l} = 1 && \forall v\in V(G),
		\tag{Assignment}\label{eq:ilp-assignment}\\
		& \sum_{v\in V(G)} x_{v,l} \le 1 && \forall l\in\{1,\ldots,\mathrm{UB}\},
		\tag{Injectivity}\label{eq:ilp-injectivity}\\
		&x_{u,l_1} + x_{v,l_2} \le 1, 
		&& \forall u \ne v, l_1+l_2 < H(u,v),
		%		& \sum_{l=1}^{\mathrm{UB}} l\cdot x_{u,l} + \sum_{l=1}^{\mathrm{UB}} l\cdot x_{v,l} \ge H(u,v)
		%		&& \forall\, u<v\in V(G),
		\tag{Radio-mean}\label{eq:ilp-radiomean}\\
		& l_{\max} \ge \sum_{l=1}^{\mathrm{UB}} l\cdot x_{v,l} && \forall v\in V(G),
		\tag{Span}\label{eq:ilp-span} \\
		& x_{v,l}\in\{0,1\},  \notag \\ & l_1, l_2, l_{\max}\in\{1,\dots,\mathrm{UB}\}.
		\tag{Domain}\label{eq:ilp-domain}
	\end{align}
	
	Constraint~\eqref{eq:ilp-assignment} assigns exactly one label to each vertex, \eqref{eq:ilp-injectivity} ensures no two vertices share a label, \eqref{eq:ilp-radiomean} enforces the pairwise constraint of
	\eqref{eq:rmn-linear}, and \eqref{eq:ilp-span} together with
	\eqref{eq:ilp-objective} extracts and minimizes $l_{\max} = \max_{v\in V(G)} h(v)$.
	Model~\eqref{eq:ilp-objective}--\eqref{eq:ilp-domain} is a faithful reformulation of Definition~\eqref{eq:radio-mean-condition}, which we record explicitly for later reference.
	
	\begin{proposition}
		\label{prop:ilp-sound}
		A vector $(x_{v,l})_{v\in V(G),\,l\in\{1,\ldots,\mathrm{UB}\}}$
		satisfies \eqref{eq:ilp-assignment}-\eqref{eq:ilp-domain} for some
		$l_{\max}\le k$ if and only if the function $h:V(G)\to\mathbb{N}$
		defined by $h(v)=\sum_{l=1}^{\mathrm{UB}} l\cdot x_{v,l}$ is a radio
		mean labeling of $G$ with $\mathrm{span}(h)\le k$.
	\end{proposition}
	\begin{proof}
		\eqref{eq:ilp-assignment} makes $h$ well-defined and single-valued
		on every $v\in V(G)$; \eqref{eq:ilp-injectivity} makes it injective,
		since two vertices sharing a label would force $\sum_v x_{v,l}\ge 2$
		for that $l$; \eqref{eq:ilp-radiomean} forbids exactly the pairs
		$(l_1,l_2)$ with $l_1+l_2<H(u,v)$ from being realized as
		$(h(u),h(v))$, which by \eqref{eq:H-def} is equivalent to
		\eqref{eq:rmn-linear}, and hence to
		\eqref{eq:radio-mean-condition}.
        Lastly, \eqref{eq:ilp-span} forces
		$l_{\max}=\max_v h(v)=\mathrm{span}(h)$. Each step is an if-and-only-if translation of the corresponding part of Definition~\eqref{eq:radio-mean-condition}, so the two feasible sets coincide.
	\end{proof}
	
	The following lemma justifies using $\mathrm{UB}=n+\mathrm{diam}(G)-1$
	as the initial upper bound, so that model~\eqref{eq:ilp-objective}-\eqref{eq:ilp-domain}
	is always feasible and $k_{\max}=n+\mathrm{diam}(G)-1$ is a safe starting point for Algorithm~\ref{alg:incremental-search}.
	
	\begin{lemma}
		\label{lem:ub-feasible}
		For every connected graph $G$ with $n=|V(G)|$,
		$rmn(G)\le n+\mathrm{diam}(G)-1$.
	\end{lemma}
	\begin{proof}
		Fix any bijection $\phi:V(G)\to\{\mathrm{diam}(G),\mathrm{diam}(G)+1,\ldots,\mathrm{diam}(G)+n-1\}$ and set
		$h=\phi$; $h$ is injective by construction and
		$\mathrm{span}(h)=\mathrm{diam}(G)+n-1$. 
        For any $u\ne v\in V(G)$, since $\phi$ is injective and its range consists of $n$ consecutive integers
		starting at $\mathrm{diam}(G)$, the two smallest values $\phi$ can jointly assign to $u$ and $v$ are $\mathrm{diam}(G)$ and $\mathrm{diam}(G)+1$, so
		$h(u)+h(v)\ge 2\mathrm{diam}(G)+1$. 
        On the other hand, since $d(u,v)\ge 1$ for
		$u\ne v$, \eqref{eq:H-def} 
        gives
		$$H(u,v)=2(\mathrm{diam}(G)-d(u,v))+1\le 2\mathrm{diam}(G)-1.$$ 
        Hence
		$$h(u)+h(v)\ge 2\mathrm{diam}(G)+1 > 2\mathrm{diam}(G)-1\ge H(u,v),$$ 
        for every pair $u\ne v$, so $h$
		satisfies \eqref{eq:rmn-linear}, and thus
		\eqref{eq:radio-mean-condition}, regardless of which vertex receives which label. 
        Therefore $h$ is a radio mean labeling of span
		$\mathrm{diam}(G)+n-1$, and $rmn(G)\le n+\mathrm{diam}(G)-1$.
	\end{proof}
	
	Lemma~\ref{lem:ub-feasible} shows that once every label lies in the window $\{\mathrm{diam}(G),\ldots,\mathrm{diam}(G)+n-1\}$, injectivity alone already forces\eqref{eq:radio-mean-condition}, independently of which vertex gets which label in that window. The search problem only becomes
	non-trivial once we ask whether a strictly smaller span
	$k<n+\mathrm{diam}(G)-1$ is also achievable.

	\subsection{Related works}
	
	Ponraj~\emph{et al.} established $rmn(G)$ exactly for graphs of diameter three and for several wheel-related families, including Sunflower, Helm, Gear, and lotus-inside-a-circle graphs, all with explicit, constructive labelings~\cite{ponraj2015}. 
	Subsequent papers extended radio mean labeling to further graph classes. Lavanya and Meera researched subdivisions of complete graphs, the Mongolian tent graph, subdivisions of friendship graphs, and diamond graphs, proving in each case explicit labelings together with the trivial but valid lower bound $rmn(G)\geq|V(G)|$~\cite{lavanya2019graceful}. Ponraj and Sathish Narayanan obtained further exact values for the subdivision of the complete bipartite graph, the corona of a complete graph with a path, and the one-point union of copies of $C_6$~\cite{ponraj2014on}, and, together with Kala, for several wheel-related graphs~\cite{ponraj2014wheel} and further subdivision graphs~\cite{ponraj2016subdivision}. Palani~\emph{et al.} determined $rmn(G)$ for the path union of graphs~\cite{palani2022pathunion}, and Aasi~\emph{et al.} studied the lexicographic product of paths, supplying a Python implementation to compute the labelings~\cite{aasi2021lexicographic}.

	Sunitha~\emph{et al.} gave $rmn(G)$ for the triangular ladder graph and for the corona-type products $P_n\odot\overline{K_2}$, $K_n\odot\overline{K_2}$, and $W_n\odot\overline{K_2}$~\cite{sunitha2017}. Each result pairs an explicit labeling $h$ with the argument that since $h$ is injective, $rmn(G)\geq \mathrm{span}(h)$. This step is logically insufficient whenever the claimed value exceeds $|V(G)|$, injectivity alone only guarantees $rmn(G)\geq|V(G)|$, not that every smaller span is infeasible.
	
	Augustine and Roy focused on studying network topologies rather than abstract graph families, deriving upper bounds on both the radio number and radio mean number of honeycomb and honeycomb-torus networks~\cite{augustine2023radio}. Unlike previous papers, their stated results are upper bounds only, with no claim of optimality.
	
	Gupta~\emph{et al.} later proposed $rmn(G)$ for arrow graphs and their subdivisions, but supply no lower-bound argument, only a labeling satisfying the radio mean condition~\cite{gupta2024radio}. 
    %A sharper failure mode appears in the cycle case of Badr et al.~\cite{badr2020integer}, later located and refuted by Saraswathi and Meera~\cite{saraswathi2022comments}, is that the claimed labeling itself is invalid, not injective at $n=7$ and violating the radio mean condition at $n\equiv0\pmod4$, so the upper bound it purports to establish does not even hold, independently of whether optimality was ever argued. We therefore treat the exact-value claims of~\cite{sunitha2017,gupta2024radio, badr2020integer} as, at best, plausible upper bounds, not independently verified optimal results.
	%The same injectivity fallacy identified above is exactly what Saraswathi and Meera~\cite{saraswathi2022comments} later located and refuted in the cycle case of~\cite{badr2020integer}. We therefore treat the exact-value claims of~\cite{sunitha2017,gupta2024radio} as plausible upper bounds, not independently verified optimal results.
	
	Beyond individual graph families, Saraswathi and Meera established general bounds on the radio mean number. For any connected graph $G$ of order $n$, $n\leq rmn(G)\leq rmn(P_n)$, obtained by relating $rmn(G)$ to the radio mean number of its diametral path~\cite{saraswathi2023bounds}. This result underlies the diametral-path-extension technique used in later algorithmic work, discussed below.
	
	The results most directly relevant to the exact approach developed in this paper concern the standard families, paths and cycles, and their history illustrates why an exact, verifiable method is needed. 
	Badr \emph{et al.} claimed closed-form values of $rmn(P_n)$ and $rmn(C_n)$ and proposed the first integer linear programming formulation for the radio mean labeling problem~\cite{badr2020integer}, minimizing $F=\sum_{i=1}^n x_i$ subject to $x_i+x_j\ge\mathrm{diam}(G)+1-d(v_i,v_j)$ with $x_i\in\{0,1\}$. 
    Both contributions were subsequently shown to be flawed. Saraswathi disproved the path formula by exhibiting a labeling of strictly smaller span~\cite{saraswathi2021paths}. 
    Saraswathi and Meera disproved the cycle formula with explicit counterexamples for $n=7$ the labeling in~\cite{badr2020integer} is not injective, and for $n\equiv0\pmod4$ it violates condition~\ref{eq:radio-mean-condition} at the vertex pair $(v_{n-1},v_n)$. 
    They further observed that the lower-bound argument of the paper does not establish optimality, and gave an improved, but still not proven optimal, upper bound for $rmn(C_n)$, $n\ge10$, leaving the exact value an open problem~\cite{saraswathi2022comments}. Independently of these correctness issues, the ILP model of~\cite{badr2020integer} is also structurally flawed, minimizing the sum of labels rather than the span $\max_i x_i$ that $rmn(G)$ requires, and constraining $x_i$ to $\{0,1\}$ rather than allowing arbitrary natural-number labels; a formal analysis, including a demonstration that this model's own published output violates injectivity, is given in Appendix~\ref{appendix:ilp-analysis}.

    Saraswathi, Meera, and Lin later revisited both problems in a single study~\cite{saraswathi2025algorithm}, building directly on the bound $rmn(G)\in[n,rmn(P_n)]$ of~\cite{saraswathi2023bounds}. 
    They proved that every integer in this range is realized as the radio mean number of some graph of order $n$ (via a family of caterpillar trees), proposed a corrected ILP formulation that minimizes $L=\sum_{i=1}^n x_i$ subject to $x_i+x_j\ge2(\mathrm{diam}(G)-d(v_i,v_j))+2$, enforcing positivity, distinctness, and the radio mean condition through explicit linear constraints, and gave a polynomial-time, $O(n^2)$, algorithm that extends a radio mean labeling of a diametral path to the whole graph, with a proof that the resulting labeling is always feasible. Crucially, both the corrected ILP and the $O(n^2)$ algorithm are guaranteed only to produce valid upper bounds, neither is proven, nor is it claimed, to return the exact radio mean number in general. 
    The corrected ILP still inherits the sum-versus-span objective mismatch of~\cite{badr2020integer}, and its constraint may be one unit too strict, discussed alongside~\cite{badr2020integer}'s issues in Appendix~\ref{appendix:ilp-analysis}. 
    In particular, our SAT-based exact approach is designed to close the gap.
    %Badr~\emph{et al.} claimed closed-form values of $rmn(P_n)$ and $rmn(C_n)$ and proposed the -integer linear programming (ILP) formulation for the radio mean labeling problem~\cite{badr2020integer}. Both contributions were subsequently shown to be flawed. 
	%Saraswathi disproved the path formula by exhibiting a labeling of strictly smaller	span~\cite{saraswathi2021paths}. Saraswathi and Meera disproved the cycle formula with explicit counterexamples: for $n=7$ the labeling in~\cite{badr2020integer} is not injective, and for $n\equiv 0\pmod 4$ it violates condition~\eqref{eq:radio-mean-condition} at the vertex pair $(v_{n-1},v_n)$. They further observed that the lower-bound argument of the paper does not establish optimality, and gave an improved, but still not proven optimal, upper bound for $rmn(C_n)$, $n\geq 10$, leaving the exact value as an open problem~\cite{saraswathi2022comments}.
	%Independently of these correctness issues, the ILP model of~\cite{badr2020integer} is also structurally flawed in three distinct ways. Most fundamentally, its objective minimizes $F=\sum_{i=1}^n x_i$, the sum of labels, rather than $\max_i x_i$, the span that $rmn(G)$ is actually defined to minimize, so the model does not correspond to the stated problem even before considering the remaining two issues. It also constrains the label variables to $\{0,1\}$, which is incompatible with assigning arbitrary natural-number labels, and it does not enforce injectivity.
	
	Saraswathi, Meera, and Lin later revisited both problems in a single study~\cite{saraswathi2025algorithm}, building directly on the bound $rmn(G)\in[n,rmn(P_n)]$ of~\cite{saraswathi2023bounds}. They proved that every integer in this range is realized as the radio mean number of some graph of order $n$ (via a family of caterpillar trees), proposed an ILP formulation that enforces positivity, distinctness, and the radio mean condition through explicit linear constraints, and gave a polynomial-time, $O(n^2)$, algorithm that extends a radio mean labeling of a diametral path to the whole graph, with a proof that the resulting labeling is always feasible. The ILP of \cite{saraswathi2025algorithm} repairs the injectivity and domain issues of \cite{badr2020integer}, but inherits the same misspecified objective, minimizing $L=\sum_{i=1}^n x_i$ rather than the span $\max_i x_i$ that $rmn(G)$ requires. Therefore, both the ILP and the $O(n^2)$ algorithm are guaranteed only to produce valid upper bounds, neither is proven, nor is it claimed, to return the exact radio mean number in general. 
    % Its radio-mean constraint is also one unit too strict, it requires $x_i+x_j \ge 2\big(\mathrm{diam}(G)+1-d(v_i,v_j)\big)$, whereas the ceiling condition $\lceil (x_i+x_j)/2\rceil \ge \mathrm{diam}(G)+1-d(v_i,v_j)$ is satisfied already at $x_i+x_j \ge 2\big(\mathrm{diam}(G)+1-d(v_i,v_j)\big)-1$, so the model rejects some feasible labelings and can report a span strictly larger than $rmn(G)$.
    In particular, $rmn(C_n)$ for $n\geq16$ remains open at the time of writing, the gap our SAT-based exact approach is designed to close.

	%	\begin{table}[h!]
		%		\centering
		%		\caption{Known and claimed results.}
		%		\label{tab:known-results}
		%		\begin{tabular}{@{}p{3.1cm}p{6.3cm}p{2.6cm}p{3.6cm}@{}}
			%			\toprule
			%			Graph & Result & Source &  \\
			%			\midrule
			%			Path $P_n$, $n=1,2,3$ & $rmn(P_n)=n$ (graceful) & \cite{badr2020integer,saraswathi2021paths} & Exact labeling, agreed by both \\
			%			\bottomrule
			%		\end{tabular}
		%	\end{table}

	\section{SAT Encoding for Radio Mean Labeling}
	\label{sec:encoding}

	\subsection{Basic Encoding} 
	\label{subsec:simp}
	
	The Basic Encoding translates the ILP model of Section~\ref{subsec:ilp} directly into CNF, constraint by constraint, with the target span $k$ substituted for $\mathrm{UB}$ and the objective~\eqref{eq:ilp-objective} dropped (since $k$ is fixed in the decision version). We reuse the ILP's binary variables $x_{v,l}$, for $v\in V(G)$ and $l\in\{1,\dots,k\}$, directly as Boolean literals: $x_{v,l}$ is true iff $h(v)=l$. Translating the assignment constraint, exactly one label per vertex, gives
	\begin{equation}
		\bigvee_{l=1}^{k} x_{v,l}, \qquad
		\neg x_{v,l} \vee \neg x_{v,l'}\ \ (l < l'),
		\qquad \forall v \in V(G),
		\label{eq:simple-assignment}
	\end{equation}
	and translating the Injectivity constraint~\eqref{eq:ilp-injectivity}, no two vertices sharing a label, gives
	\begin{equation}
		\neg x_{u,l} \vee \neg x_{v,l}, \qquad \forall u<v \in V(G),\ \forall l.
		\label{eq:simple-injectivity}
	\end{equation}
	Since \eqref{eq:simple-assignment} forces $\sum_l l\cdot x_{v,l} = h(v)$, translating the constraint~\eqref{eq:ilp-radiomean} amounts to forbidding, for every pair of vertices, every joint assignment of two labels whose sum falls short of the threshold:
	\begin{equation}
		\neg x_{u,l_1} \vee \neg x_{v,l_2}, \forall u<v \in V(G), \forall l_1+l_2 < H(u,v).
		\label{eq:simple-radiomean}
	\end{equation}
	The constraints~\eqref{eq:ilp-span} and \eqref{eq:ilp-objective} have no CNF counterpart. In the decision version, satisfiability of \eqref{eq:simple-assignment}-\eqref{eq:simple-radiomean} at a fixed $k$ already asks exactly whether $l_{\max}\le k$ is achievable, so no separate span-extraction clause is needed.
	
	This one-to-one correspondence with the ILP model makes the Basic Encoding a useful sanity check and baseline. Clause family~\eqref{eq:simple-radiomean} requires $\Theta(k^2)$ clauses per vertex pair (Table~\ref{tab:complexity}, $O(n^4)$ overall since $k=\Theta(n)$ for the families studied here), which becomes impractical as $n$ grows and motivates the Order Encoding below.

	\subsection{Order Encoding} 
	\label{subsec:proposed}
	
	We encode a candidate labeling $h$ using two families of Boolean variables, order variables $G_{v,l}$, for $v \in V(G)$ and $l \in \{1,\dots,k+1\}$, with the intended meaning $G_{v,l} = \text{true} \iff h(v) \ge l$, and exact-value variables $x_{v,l}$, for $v \in V(G)$ and $l \in \{1,\dots,k\}$, the same variables used by \eqref{eq:simple-assignment}-\eqref{eq:simple-radiomean}, with the intended meaning $x_{v,l} = \text{true} \iff h(v) = l$. 
	The $G_{v,l}$ family is a unary encoding of $h(v)$, for fixed $v$, the sequence $G_{v,1},\dots,G_{v,k+1}$ is intended to be monotonically non-increasing, switching from true to false exactly at position $h(v)+1$. 
	\begin{equation}
		x_{v,l} \iff G_{v,l} \wedge \neg G_{v,l+1}, \qquad \forall v, \; 1 \le l \le k,
		\label{eq:link}
	\end{equation}
	which means the constraint~\eqref{eq:ilp-assignment} has no direct translation on $x$ here and must instead be reproduced indirectly through $G$, by monotonicity,
	\begin{equation}
		G_{v,l+1} \Rightarrow G_{v,l}, \qquad \forall v,\; 1 \le l \le k,
		\label{eq:monotonicity}
	\end{equation}
	together with the upper bound $\neg G_{v,k+1}$ and the trivial lower bound $G_{v,1}$ for every $v$.
	The latter imposed as a permanent unit clause, or equivalently as a unit-clause assumption re-asserted at every solver call, so tighter lower bounds can be substituted during the incremental search. 
	The constraint~\eqref{eq:ilp-injectivity} translates verbatim to the same clause as \eqref{eq:simple-injectivity},
	\begin{equation}
		\neg x_{u,l} \vee \neg x_{v,l}, \qquad \forall u < v \in V(G),\; 1 \le l \le k,
		\label{eq:injectivity}
	\end{equation}
	with no accompanying exactly-one clause on $x$, unlike \eqref{eq:simple-assignment}. For the constraint~\eqref{eq:ilp-radiomean}, pairs with $H(u,v) \le 3$ are
	trivially satisfied, since injectivity already forces $h(u)\ne h(v)$ and the minimum achievable sum of two distinct positive labels is $1+2=3$;
	such pairs are omitted (this covers exactly the pairs at distance $\mathrm{diam}(G)-1$ or $\mathrm{diam}(G)$). For every remaining pair $u,v \in V(G)$, we replace the $\Theta(k^2)$ clauses of \eqref{eq:simple-radiomean} for that pair with
	\begin{equation}
		G_{u,l} \vee G_{v,\,H(u,v)-l+1}, \forall l ,  1 \le H(u,v)-l+1 \le k+1 .
		\label{eq:rmn-core}
	\end{equation}
	Finally, since \eqref{eq:rmn-core} is a purely disjunctive formulation and offers CDCL solvers only weak unit propagation, we derive its implicative form on $x$, whenever vertex $u$ is assigned exactly label $\ell$, the minimum admissible label of any vertex $v$ is fixed and can be asserted directly.
	%	\begin{equation}
		%		x_{u,\ell} \Rightarrow
		%		\begin{cases}
			%			G_{v,\,H(u,v)-\ell} & \text{if } 1 < H(u,v)-\ell \le k, \\
			%			 & \text{if } H(u,v)-\ell > k,
			%		\end{cases}
		%		\label{eq:prev-label}
		%	\end{equation}
	
	\begin{theorem}[Equivalence of the Order Encoding]
		\label{thm:encoding-equiv}
		A truth assignment to $(G_{v,l})_{v,l}$ and $(x_{v,l})_{v,l}$
		satisfies \eqref{eq:link}--\eqref{eq:rmn-core} together with
		$\neg G_{v,k+1}$ and $G_{v,1}$ for every $v$ if and only if the
		decoded function $h(v)=\max\{l:G_{v,l}\text{ true}\}$ is a radio
		mean labeling of $G$ with $\mathrm{span}(h)\le k$; that is, the
		Order Encoding is sound and complete relative to the simple
		encoding of Section~\ref{subsec:simp}, and hence, by
		Proposition~\ref{prop:ilp-sound}, relative to the ILP model of
		Section~\ref{subsec:ilp}.
	\end{theorem}
	\begin{proof}
		The constraints \eqref{eq:link} and \eqref{eq:monotonicity} together with the bounding clauses make variables $x$ well-defined exactly as intended. 
		Since $G_{v,1}$ is true, $G_{v,k+1}$ is false, and the thermometer is forced non-increasing, every satisfying assignment has a unique switch-off point $l^\ast=\max\{l:G_{v,l}\text{ true}\}$ for each $v$, so \eqref{eq:link} makes $x_{v,l^\ast}$ the only true literal among $x_{v,1},\dots,x_{v,k}$, reproducing \eqref{eq:simple-assignment} without an explicit exactly-one clause. 
		Besides, \eqref{eq:rmn-core} excludes exactly the same assignments as \eqref{eq:simple-radiomean}, writing $h(u),h(v)$ for the decoded labels, if $h(u)+h(v)\ge H(u,v)$ but some instance of \eqref{eq:rmn-core} were violated, then $G_{u,l}$ and $G_{v,H(u,v)-l+1}$ would both be false for some $l$, giving $h(u)+h(v)\le (l-1)+(H(u,v)-l)=H(u,v)-1$, a contradiction. Conversely, if \eqref{eq:rmn-core} holds throughout but $h(u)+h(v)<H(u,v)$, instantiating at $l=h(u)+1$ forces $G_{u,h(u)+1}$ false and hence $G_{v,H(u,v)-h(u)}$ true, giving $h(v)\ge H(u,v)-h(u)$, again a contradiction. 
		Lastly, the propagation-strengthening clauses add no new information, each is a resolvent of Variable Linking and Radio-mean Core, obtained by resolving $x_{u,\ell}\Rightarrow\neg G_{u,\ell+1}$ against the instance of \eqref{eq:rmn-core} at $l=\ell+1$ when $H(u,v)-\ell\le k$, or, when $H(u,v)-\ell>k$, against the fact that $G_{v,H(u,v)-\ell}$ is already forced false by the upper bound together with \eqref{eq:monotonicity}. 
		So they change no satisfying assignment; they only move this inference from conflict analysis to unit propagation, triggering as soon as a single label is fixed and substantially pruning the search tree in practice.
		Together with \eqref{eq:injectivity} being syntactically identical to \eqref{eq:simple-injectivity}, these points establish the claimed equivalence.
	\end{proof}

	\begin{table}[h]
		\centering
		\small
		\caption{Asymptotic size of each formulation ($n = |V(G)|$).}
		\label{tab:complexity}
		\begin{tabular}{l r r}
			\toprule
			Formulation & \#Variables & \#Clauses/Rows \\
			\midrule
			ILP model (\ref{subsec:ilp})              & $O(n^2)$ & $O(n^4)$ \\
			Basic Encoding (\ref{subsec:simp})        & $O(n^2)$ & $O(n^4)$ \\
			Order Encoding (\ref{subsec:proposed})  & $O(n^2)$ & $O(n^3)$ \\
			\bottomrule
		\end{tabular}
	\end{table}
	
	The reduction comes entirely from the radio-mean family, $\Theta(k^2)$ clauses per vertex pair in \eqref{eq:simple-radiomean} versus $O(k)$ per pair in \eqref{eq:rmn-core}, while every other clause family,
	Variable Linking~\eqref{eq:link}, Monotonicity~\eqref{eq:monotonicity},
	Injectivity~\eqref{eq:injectivity}, 
    the propagation-strengthening clauses, and the symmetry-breaking clauses of Section~\ref{subsec:sym}, is $O(nk)=O(n^2)$ or smaller. 
    This drops the Order Encoding to $O(n^3)$ clauses overall, one order below both the Basic Encoding and the ILP model, at the same $O(n^2)$ variable count. The bound describes only the size of the clause database built once, before the loop of Algorithm~\ref{alg:incremental-search} begins, not the number of \textsc{Solve} calls or conflicts explored. Since both SAT and ILP are NP-hard in general, it gives no runtime guarantee by itself, consistent with the wide variation in Time observed across $n$ in Section~\ref{sec:results}.
	
	\subsection{Symmetry Breaking}
	\label{subsec:sym}
	The vertex sets of $P_n$ and $C_n$ carry non-trivial automorphism groups, so distinct satisfying assignments of Section~\ref{subsec:proposed} may
	represent the same labeling up to an automorphism, and an unbroken solver
	re-explores this symmetry at every node. 
    We add static clauses on $G_{v,l}$ that pick one canonical representative per automorphism orbit.
	For vertices $u,v$, the clauses
	\begin{equation}
		G_{u,l} \Rightarrow G_{v,l+1}, \qquad \forall l \in \{1,\dots,k-1\},
		\label{eq:order-lt}
	\end{equation}
	enforce $h(u)<h(v)$, since $G_{u,l}$ true forces $h(v)\ge l+1>h(u)$ for
	every threshold $h(u)$ reaches.
	
	\begin{lemma}[Soundness of orbit-representative clauses]
		\label{lem:sb-sound}
		Let $\sigma$ be an automorphism of $G$ and let $S$ be a set of
		clauses over $(G_{v,l})_{v,l}$ such that, for every labeling $h$
		satisfying \eqref{eq:link}-\eqref{eq:rmn-core} at span $k$, at
		least one of $h$ and $h\circ\sigma$ satisfies $S$. Then
		\eqref{eq:link}-\eqref{eq:rmn-core} conjoined with $S$ is
		satisfiable at span $k$ if and only if
		\eqref{eq:link}-\eqref{eq:rmn-core} alone is, so adding $S$ does
		not change $rmn(G)$.
	\end{lemma}
	\begin{proof}
		If \eqref{eq:link}-\eqref{eq:rmn-core}$\,\wedge\,S$ is satisfiable
		at span $k$ then so is \eqref{eq:link}-\eqref{eq:rmn-core} alone,
		since $S$ is an added constraint. Conversely, suppose $h$
		satisfies \eqref{eq:link}-\eqref{eq:rmn-core} at span $k$. Since
		$\sigma$ is an automorphism of $G$, $h\circ\sigma$ is again a radio
		mean labeling of the same span, because $d(\sigma(u),\sigma(v))=d(u,v)$
		for every $u,v$, so $H(\sigma(u),\sigma(v))=H(u,v)$ and
		\eqref{eq:rmn-linear} transfers unchanged along $\sigma$; hence
		$h\circ\sigma$ also satisfies \eqref{eq:link}-\eqref{eq:rmn-core}
		at span $k$ by Theorem~\ref{thm:encoding-equiv}. By hypothesis, at
		least one of $h,h\circ\sigma$ satisfies $S$, giving a satisfying
		assignment of \eqref{eq:link}-\eqref{eq:rmn-core}$\,\wedge\,S$ at
		span $k$.
	\end{proof}
	
	Instances of \eqref{eq:order-lt} satisfy the hypothesis of
	Lemma~\ref{lem:sb-sound} precisely when $\sigma$ swaps $u$ and $v$: if
	$h(u)<h(v)$ already then $h$ itself satisfies \eqref{eq:order-lt} at
	$(u,v)$, and if $h(u)>h(v)$ then $h\circ\sigma$ does (since
	injectivity rules out $h(u)=h(v)$), so at least one of the two always
	satisfies the clause, and Lemma~\ref{lem:sb-sound} applies.
	
	$P_n$'s only non-trivial automorphism is the end-to-end reflection
	$v\mapsto n-1-v$, interchanging endpoints $0$ and $n-1$; since Injectivity
	already forces $h(0)\ne h(n-1)$, either endpoint labeling is achievable
	by some reflection of the other, so fixing the order between them,
	\begin{equation}
		h(0) < h(n-1),
		\label{eq:sb-path}
	\end{equation}
	an instance of \eqref{eq:order-lt} at $u=0,v=n-1$, breaks the reflection
	without discarding any achievable $k$, by Lemma~\ref{lem:sb-sound}. Since
	$\mathrm{Aut}(P_n)=\{\mathrm{id},\sigma\}$ has order 2, this single
	constraint eliminates the entire non-trivial symmetry of the path.
	
	$C_n$ additionally admits $n$ rotations, giving an automorphism group of
	order $2n$ generated by the $n$ rotations together with a reflection.
	Since some rotation always moves the vertex attaining the
	smallest label to index $0$, we may fix, without loss of generality,
	\begin{equation}
		h(0) = 1,
		\label{eq:sb-cycle-rot}
	\end{equation}
	encoded as $G_{0,1}\wedge\neg G_{0,2}$ in the incremental search, where the admissible range shrinks each
	iteration to the top window $\{k-n+1,\dots,k\}$, 
	this is instead an assumption pinning $h(0)$ to $k-n+1$, of which \eqref{eq:sb-cycle-rot} is the base case $k=n$.
	Constraint~\eqref{eq:sb-cycle-rot} breaks only the rotational part of
	$\mathrm{Aut}(C_n)$: it selects, among the $n$ rotations of a given
	labeling, the unique one placing the smallest label at vertex $0$, but
	it does not, by itself, distinguish that labeling from its reflection.
	Combining~\eqref{eq:sb-cycle-rot} with an order constraint of the form
	\eqref{eq:order-lt} between the two vertices adjacent to $0$ would
	additionally break this remaining reflection; the experiments of
	Section~\ref{sec:results} use~\eqref{eq:sb-cycle-rot} alone, so a
	residual factor-of-two reflective symmetry remains unbroken on
	cycles, and closing it is left as an immediate extension.

	\subsection{Search Strategy}
	\label{subsec:search}
	
	The value $rmn(G)$ is found by repeatedly calling an incremental SAT solver on a single, persistent CNF instance, decreasing the target span $k$ until the first unsatisfiable call. All hard clauses are asserted once, before the loop begins, with variable indices fixed relative to the closed-form bound $k_{max} = n + \mathrm{diam}(G)-1$. The solver is never rebuilt or discarded during the search. 
	
	\begin{algorithm}[h]
		\caption{Incremental search for $rmn(G)$}
		\label{alg:incremental-search}
		\begin{algorithmic}[1]
			\REQUIRE Graph $G$; $k_{\max} = n+\mathrm{diam}(G)-1$
			\ENSURE $rmn(G)$
			\STATE Initialize solver $S$
			\STATE Assert hard constraints into $S$
			\STATE $k \gets k_{\max}$,\quad $k^\ast \gets \textsc{null}$
			\REPEAT
			\STATE $\alpha \gets$ lower-bound assumption at $k$ 
			%(for cycles, the rotation pin $h(0)=k-n+1$)
			\STATE Assert $\neg x_{v,k+1}$ for all $v$ into $S$
			%\COMMENT{permanently forbids span $k+1$}
			\IF{$S.\text{Solve}(\alpha) = \textsc{sat}$}
			\STATE $k^\ast \gets k$; \quad $k \gets k-1$
			\ELSE
			\RETURN $k^\ast$
			\ENDIF
			\UNTIL{\textsc{false}}
		\end{algorithmic}
	\end{algorithm}
	
	The upper bound is tightened by a clause asserted permanently into $S$, since an infeasible span never needs reconsidering; the lower bound, by contrast, is passed as an assumption and relaxed each call without touching $S$, with the cycle's rotation pin likewise tracking the shrinking window $\{k-n+1,\dots,k\}$ rather than the fixed range of \eqref{eq:sb-cycle-rot}. 
	The clause database is built exactly once and the solver retains learned clauses across all prior calls to \textsc{Solve}, so most of the reasoning behind span $k$'s feasibility remains useful at span $k-1$.
	
	\begin{theorem}[Correctness of Algorithm~\ref{alg:incremental-search}]
		\label{thm:alg-correct}
		If Algorithm~\ref{alg:incremental-search} terminates, it returns
		$rmn(G)$.
	\end{theorem}
	\begin{proof}
		By Lemma~\ref{lem:ub-feasible}, $k_{\max}=n+\mathrm{diam}(G)-1$ is a feasible span, so the loop body executes for $k=k_{\max}$ and \textsc{Solve}
		returns \textsc{sat}, setting $k^\ast\gets k_{\max}$. 
        At every subsequent iteration, the clause $\neg x_{v,k+1}$ asserted for the previous $k$ permanently forbids span $k+1$ in $S$, so once the loop reaches some $k'$ for which \textsc{Solve} returns \textsc{unsat}, every span $k''\le k'$ has been ruled infeasible by the accumulated clauses, and by Theorem~\ref{thm:encoding-equiv} this means no radio mean labeling of $G$ with span $\le k'$ exists. 
        Since $k$ decreases by exactly $1$ each iteration, the last value for which \textsc{Solve} returned \textsc{sat} is $k^\ast=k'+1$, which by Theorem~\ref{thm:encoding-equiv} is realized by an explicit radio mean labeling. Hence $k^\ast$ is both achievable and, by the previous paragraph, minimal, so $rmn(G)=k^\ast$, and the algorithm returns this value upon termination.
	\end{proof}
	
	Theorem~\ref{thm:alg-correct} is conditioned on termination because the loop is bounded by construction, at most $k_{\max}-n+1$ iterations (past which no smaller span can be feasible for a graph on
	$n$ vertices), each a single call to a terminating SAT solver on a finite CNF instance, so termination itself is guaranteed.
    The conditional phrasing is retained only to separate the termination argument from the optimality argument.

	\section{Experiment results and Discussion }
	
	\subsection{Experimental Setup}
	\label{sec:experiments}
	We evaluate the Order SAT-based approach on path graphs $P_n$ and cycle graphs $C_n$ for $n=3,\dots,50$, a range that subsumes every instance size reported in the papers we compare against Badr et al.~\cite{badr2020integer}, who give closed-form upper bounds and an ILP formulation for both families;  Saraswathi and Meera~\cite{saraswathi2022comments}, who showed Badr et al.'s cycle formula is unsound for $n\ge 16$ and give a corrected upper bound and Saraswathi, Meera, and Lin~\cite{saraswathi2025algorithm}, repaired Badr et al.'s ILP model and give a polynomial-time approximation algorithm. We re-implemented  that algorithm \cite{saraswathi2025algorithm} for general graphs directly and use it as a baseline here.
	All three baselines report upper bounds rather than certified optima, where only an upper bound is reported, we take it as the best previously published bound for that instance.

	%In the same instances, we run the Basic Encoding (Section~\ref{subsec:simp}), the Order Encoding (Section~\ref{subsec:proposed}) with and without the symmetry-breaking clauses of Section~\ref{subsec:sym}, and the ILP model of Section~\ref{subsec:ilp} solved to proven optimality by CPLEX and Gurobi, all under the same span-decision structure so every method answers the same sequence of decision instances.
	
	SAT-based methods are implemented in Python, via PySAT with the CaDiCaL~1.9.5 backend. ILP instances are solved with CPLEX~22.1.2 and Gurobi~13.0.2. All runs execute on an Intel Core i7-10750H @ 2.60\,GHz, 32\,GB RAM under Windows 11 Pro with a wall-clock timeout of 900\,s per instance. 
	Every returned labeling is independently checked against the radio-mean condition~\eqref{eq:rmn-linear} before being counted as solved, guarding against encoding or solver bugs producing a spurious certificate.
	
	For each method and family, \emph{Time} is measured differently depending on the reported \emph{Status}. 
    %In the detailed per-instance tables of Appendix~\ref{appendix:full-tables}, \textsc{OPT} is marked with an asterisk (*) and \textsc{TO} is left unmarked. When \emph{Status} is \textsc{OPT}, \emph{Time} is the total wall-clock time to certify optimality, that is, the elapsed time up to and including the final \textsc{Solve} call that proved no smaller span is feasible, and therefore covers both finding the reported labeling and proving it minimal. When \emph{Status} is \textsc{TO}, \emph{Time} instead reports only the time at which the best feasible labeling was found, since the subsequent calls needed to rule out smaller spans did not finish within the 900\,s budget and contribute no further useful bound.
	For each method and family, \emph{Time} is measured differently depending on the reported \emph{Status}. When \emph{Status} is \textsc{OPT}, \emph{Time} is the total wall-clock time to certify optimality, that is, the elapsed time up to and including the final \textsc{Solve} call that proved no smaller span is feasible, and therefore covers both finding the reported labeling and proving it minimal.  
	When \emph{Status} is \textsc{TO}, \emph{Time} instead reports only the time at which the best feasible labeling was found, since the subsequent calls needed to rule out smaller spans did not finish within the 900\,s budget and contribute no further useful bound. 
	
	%For each method and family we report a feasible labeling returned within the timeout (\#Solved ), span proven minimal or a proven-optimal ILP status (\#Optimal), returned span strictly below the best bound previously published across the baselines (\#New), taking corrected values where a later paper supersedes an earlier one), and running time to termination, with instances reaching the timeout reported as TO. 

	\subsection{Evaluation of Symmetry Breaking}
	\label{sec:results}

	\begin{table*}[h]
	\centering
	\caption{Comparison of All Methods With and Without Symmetry Breaking.}
	\label{tab:solved-best-opt}
	\begin{tabular}{l l r r r r r r r r}
		\toprule
		& & \multicolumn{2}{c}{Basic SAT} & \multicolumn{2}{c}{Order SAT} & \multicolumn{2}{c}{CPLEX} & \multicolumn{2}{c}{Gurobi} \\
		\cmidrule(lr){3-4} \cmidrule(lr){5-6} \cmidrule(lr){7-8} \cmidrule(lr){9-10}
		& & No-SB & SB & No-SB & SB & No-SB & SB & No-SB & SB \\
		\midrule
		\multirow{3}{*}{\makecell[c]{$C_n $ \\ $n = 5, \ldots,50$}}
		 & \#Solved & 46 & 46 & 46 & 46 & 46 & 46 & 46 & 46 \\
		 & \#Best   & 41 & 41 & \textbf{46} & \textbf{46} & \textbf{46} & \textbf{46} & \textbf{46} & \textbf{46} \\
		 & \#OPT    & 9  & 10 & 14 & 16 & \textbf{46} & \textbf{46} & \textbf{46} & \textbf{46} \\
		\midrule
		\multirow{3}{*}{\makecell[c]{$P_n $ \\ $n = 3, \ldots,50$}}
		 & \#Solved & \textbf{48} & \textbf{48} & \textbf{48} & \textbf{48} & 42 & 41 & \textbf{48} & \textbf{48} \\
		 & \#Best   & 44 & 45 & \textbf{48} & \textbf{48} & 42 & 41 & \textbf{48} & \textbf{48} \\
		 & \#OPT    & 12 & 12 & 16 & 17 & 42 & 40 & \textbf{48} & \textbf{48} \\
		\bottomrule
	\end{tabular}
    \end{table*}
    
    Table~\ref{tab:solved-best-opt} summarizes solving strength across all four methods, with and without symmetry breaking, on both graph families. Full per-instance results appear in Appendix~\ref{appendix:full-tables} (Table~\ref{tab:basic-cycle-path}, and~\ref{tab:sb-cycle} for $C_n$,~\ref{tab:sb-path} for $P_n$). 
    Both ILP solvers certify optimality across the entire tested range on cycles. CPLEX and Gurobi confirm the optimum, with or without SB, for all 46 instances, $n=5$ through $50$. The Order SAT encoding certifies optimality only for a sub-range, from $n=10$ to $n=20$ with SB and from $n=10$ to $n=18$ without SB (marked with asterisks in Appendix Table~\ref{tab:sb-cycle}), and returns a feasible but uncertified bound for every larger instance up to $n=50$. Despite this gap in certification strength, every one of the 46 instances agrees on exactly the same $rmn(C_n)$ value across all eight method variants, so the uncertified feasible bounds returned by the SAT encoding after timeout are, in every tested case up to $n=50$, already the true optimum, just not yet proven as such within the time budget used here.

    Running time grows steadily but stays modest for both ILP solvers, from under 0.2\,s at $n=10$ to about 11\,s at $n=50$ for CPLEX and from about 0.07\,s to roughly 44-50\,s for Gurobi, a steeper slope despite both solving every instance (Appendix Table~\ref{tab:sb-cycle}). At $n=50$ SB is modestly faster for both, by about 18\% for CPLEX and 14\% for Gurobi, though the margin reverses at several intermediate $n$. 
    For the Order SAT encoding the pattern is sharper, SB is faster on all 9 jointly-certified instances ($n=10$ through $18$), by a mean factor of about 12.6 times, growing from roughly 1.7 times at $n=10$ to over 26 times at $n=18$, so its benefit grows with instance size even as the encoding's certified range stays far short of CPLEX and Gurobi. 
    This contrast follows from how each search space is reduced. In the SAT encoding, symmetry breaking is a set of hard clauses the CDCL solver explores directly, so it can only prune assignments it would otherwise consider, never redirect the search, which is why %SB never hurts and 
    its advantage compounds as the unconstrained space grows with $n$. In an ILP solver, the same constraints instead reshape the linear relaxation and the branch-and-cut tree, so their effect depends on how the solver's own heuristics, branching variable selection and cutting-plane generation among them, interact with the added rows, helping or hindering depending on the instance.

    On paths, Table~\ref{tab:solved-best-opt} shows the same overall pattern, now extended to the full range $n=3$ through $n=50$ (Appendix Table~\ref{tab:sb-path}), which sharpens the contrast between the two ILP solvers already visible on cycles. Gurobi certifies optimality on every one of the 48 tested instances, growing gracefully from under 0.1\,s to a few hundred seconds at the largest sizes. CPLEX certifies fewer, 42 of 48 instances without SB and 40 of 48 with SB. It times out at $n=43$ with SB and exhausts available memory entirely from $n=44$ with SB and $n=45$ without, so the memory limitation sets in progressively from the low forties rather than being specific to the largest tested size. The order SAT encoding certifies only up to $n=18$ without SB and $n=19$ with SB and returns feasible, uncertified bounds beyond that. Every one of these uncertified bounds already matches the value CPLEX or Gurobi later certifies.
    
    On paths, the effect of SB on ILP wall-clock time is the reverse of what it was on cycles. SB is the slower variant more often than not for both solvers, on 23 of the 28 jointly-certified instances up to $n=30$ for CPLEX and 17 of 28 for Gurobi, with mean time ratios at or below parity (0.91 for CPLEX, 1.00 for Gurobi). The one clear exception is $n=50$, where Gurobi with SB is about 22\% faster. This reversal from the cycle results reinforces that SB's effect on an ILP solver's branch-and-cut search is not intrinsic to the symmetry-breaking constraints themselves but depends on how the added rows interact with the solver's own heuristics for a given family and size, a single reflection for paths against a full rotation-plus-reflection group for cycles, with the two solvers responding in family-specific and not always predictable ways.

    The Basic SAT, included in Table~\ref{tab:solved-best-opt} purely for cross-validation since it shares no code with the proposed encoding, CPLEX, or Gurobi, is the weakest method by every measure. It certifies optimality on only 9 of 46 cycle instances without SB and 10 with SB, and 12 of 48 path instances regardless of SB (Appendix Table~\ref{tab:basic-cycle-path}). SB extends its certified range by exactly one instance on cycles, from $n=13$ to $n=14$, and leaves the path range unchanged at $n=3$ through $14$. Beyond this narrow certified range, its own No-SB and SB arms occasionally disagree with each other on the best-found bound, consistent with ordinary search-budget variance rather than a systematic difference between the two arms. 
    Compared against the certified truth from CPLEX and Gurobi (Appendix Tables~\ref{tab:sb-path} and~\ref{tab:sb-cycle}), the Basic SAT's best-found bound is one unit higher at 7 cycle instances ($n = 32, 33, 41, 42, 43, 44, 50$) and 4 path instances ($n = 34, 35, 42, 43$). This is a direct consequence of the clause blowup in its direct CNF translation of the ILP model (Table~\ref{tab:complexity}), with far more clauses to search through than the Order SAT at the same $k$.

	\subsection{Comparison against published baselines}
	\label{subsec:res-baseline}
	
	Table~\ref{tab:best-cycle} and Table~\ref{tab:best-path} compare the best certified span from each method against the baselines, instance by instance. 
    The three sub-columns under \cite{badr2020integer} are transcribed directly from the paper's own results, in which Std. RM is the closed-form value from the paper's Theorem, Alg.\ is the output of their proposed heuristic algorithm, and ILP is the output of their own ILP formulation solved in MATLAB.
	
    \begin{table*}[t]
	\centering
	\caption{Best-known $rmn(C_n)$.}
	\label{tab:best-cycle}
	\begin{tabular}{r c c c c c r@{}l r@{}l r@{}l r@{}l}
		\toprule
		\multirow{2}{*}{$n$} & \multicolumn{3}{c}{\cite{badr2020integer}} & \multirow{2}{*}{\cite{saraswathi2022comments}} & \multirow{2}{*}{\cite{saraswathi2025algorithm}} & \multicolumn{2}{c}{\multirow{2}{*}{Basic SAT}} & \multicolumn{2}{c}{\multirow{2}{*}{Order SAT}} & \multicolumn{2}{c}{\multirow{2}{*}{CPLEX}} & \multicolumn{2}{c}{\multirow{2}{*}{Gurobi}} \\
		\cmidrule(lr){2-4}
		 & Std. RM & Alg. & ILP & & & & & & & & & & \\
		\midrule
		5  & 5  & 6  & 6  & 5  & 5  & 5  &*& 5  &*& 5  &*& 5  &* \\
		6  & 6  & 8  & 8  & 6  & 6  & 6  &*& 6  &*& 6  &*& 6  &* \\
		7  & 7  & 9  & 9  & 7  & 7  & 7  &*& 7  &*& 7  &*& 7  &* \\
		8  & 8  & 11 & 11 & 8  & 9  & 8  &*& 8  &*& 8  &*& 8  &* \\
		9  & 9  & 12 & 12 & 9  & 9  & 9  &*& 9  &*& 9  &*& 9  &* \\
		10 & 10 & 14 & 14 & 11 & 11 & 11 &*& 11 &*& 11 &*& 11 &* \\
		11 & 12 & 15 & 15 & 12 & 12 & 12 &*& 12 &*& 12 &*& 12 &* \\
		12 & 14 & 17 & 17 & 14 & 14 & 14 &*& 14 &*& 14 &*& 14 &* \\
		13 & 15 & 18 & 18 & 15 & 14 & 14 &*& 14 &*& 14 &*& 14 &* \\
		14 & 17 & 20 & 20 & 17 & 16 & 16 &*& 16 &*& 16 &*& 16 &* \\
		15 & 18 & 21 & 21 & 18 & 17 & 17 & & 17 &*& 17 &*& 17 &* \\
		16 & 20 & 23 & 23 & 19 & 19 & 19 & & 19 &*& 19 &*& 19 &* \\
		17 & 21 & 24 & 24 & 20 & 20 & 20 & & 20 &*& 20 &*& 20 &* \\
		18 & 23 & 26 & 26 & 22 & 22 & \textbf{21} & & \textbf{21} &\textbf{*}& \textbf{21} &\textbf{*}& \textbf{21} &\textbf{*} \\
		19 & 24 & 27 & 27 & 23 & 23 & \textbf{22} & & \textbf{22} &\textbf{*}& \textbf{22} &\textbf{*}& \textbf{22} &\textbf{*} \\
		20 & 26 & 29 & 29 & 25 & 24 & 24 & & 24 &*& 24 &*& 24 &* \\
		21 & 27 & 30 & 30 & 26 & 25 & 25 & & 25 & & 25 &*& 25 &* \\
		22 & 29 & 32 & 32 & 28 & 27 & 27 & & 27 & & 27 &*& 27 &* \\
		23 & 30 & 33 & 33 & 29 & 28 & 28 & & 28 & & 28 &*& 28 &* \\
		24 & 32 & 35 & 35 & 31 & 30 & 30 & & 30 & & 30 &*& 30 &* \\
		25 & 33 & 36 & 36 & 31 & 31 & \textbf{30} & & \textbf{30} & & \textbf{30} &\textbf{*}& \textbf{30} &\textbf{*} \\
		26 & 35 & 38 & 38 & 33 & 33 & \textbf{32} & & \textbf{32} & & \textbf{32} &\textbf{*}& \textbf{32} &\textbf{*} \\
		27 & 36 & 39 & 39 & 34 & 34 & \textbf{33} & & \textbf{33} & & \textbf{33} &\textbf{*}& \textbf{33} &\textbf{*} \\
		28 & 38 & 41 & 41 & 36 & 36 & \textbf{35} & & \textbf{35} & & \textbf{35} &\textbf{*}& \textbf{35} &\textbf{*} \\
		29 & 40 & 43 & 43 & 37 & 37 & \textbf{36} & & \textbf{36} & & \textbf{36} &\textbf{*}& \textbf{36} &\textbf{*} \\
		30 & 41 & 44 & 44 & 39 & 38 & 38 & & 38 & & 38 &*& 38 &* \\
		\midrule
		\multicolumn{6}{r}{\#New (over 26 instances)} & 7 & & 7 & & 7 & & 7 & \\
		\bottomrule
	\end{tabular}
    \end{table*}

	Two distinct outcomes emerge from this comparison. First, for $n = 13, \ldots, 17$ and $n = 20, \ldots, 24$, our certified optimum matches the upper bound calculated by the algorithm in \cite{saraswathi2025algorithm}. 
    The contribution here is a proof of optimality for a value the heuristic already reached but never certified, together with refuting the closed-form values, which remain one unit too high at $n = 13, \ldots, 17$. Second, for $n = 18, 19$ and $n = 25, \ldots, 29$, our certified span is strictly below the best previously computable bound, so the improvement is a genuinely smaller, certified value of $rmn(C_n)$, not merely a certificate of an already-known bound. Solving strength continues to differ sharply beneath this shared answer that Gurobi and CPLEX both certify optimality on all 26 of 26 instances in this range, while the Order SAT encoding certifies only 16 of 26, from $n = 5$ through $20$.

    \begin{table*}[h]
	\centering
	\caption{Best-known $rmn(P_n)$}
	\label{tab:best-path}
	\begin{tabular}{r r r r r r r@{}l r@{}l r@{}l r@{}l}
		\toprule
		\multirow{2}{*}{$n$} & \multicolumn{3}{c}{\cite{badr2020integer}} & \multirow{2}{*}{\cite{saraswathi2021paths}} & \multirow{2}{*}{\cite{saraswathi2025algorithm}} & \multicolumn{2}{c}{\multirow{2}{*}{Basic SAT}} & \multicolumn{2}{c}{\multirow{2}{*}{Order SAT}} & \multicolumn{2}{c}{\multirow{2}{*}{CPLEX}} & \multicolumn{2}{c}{\multirow{2}{*}{Gurobi}} \\
		\cmidrule(lr){2-4}
		 & Std. RM & Alg. & ILP & & & & & & & & & & \\
		\midrule
		3  & 3  & 4  & 4  & 3  & 3  & 3  &*& 3  &*& 3  &*& 3  &* \\
		4  & 5  & 6  & 6  & 4  & 4  & 4  &*& 4  &*& 4  &*& 4  &* \\
		5  & 7  & 8  & 8  & 6  & 6  & 6  &*& 6  &*& 6  &*& 6  &* \\
		6  & 9  & 10 & 10 & 8  & 8  & \textbf{7}  &\textbf{*}& \textbf{7}  &\textbf{*}& \textbf{7}  &\textbf{*}& \textbf{7}  &\textbf{*} \\
		7  & 11 & 12 & 12 & 9  & 9  & 9  &*& 9  &*& 9  &*& 9  &* \\
		8  & 13 & 14 & 14 & 11 & 11 & 11 &*& 11 &*& 11 &*& 11 &* \\
		9  & 15 & 16 & 16 & 13 & 13 & 13 &*& 13 &*& 13 &*& 13 &* \\
		10 & 17 & 18 & 18 & 15 & 15 & \textbf{14} &\textbf{*}& \textbf{14} &\textbf{*}& \textbf{14} &\textbf{*}& \textbf{14} &\textbf{*} \\
		11 & 19 & 20 & 20 & 16 & 16 & 16 &*& 16 &*& 16 &*& 16 &* \\
		12 & 21 & 22 & 22 & 18 & 18 & 18 &*& 18 &*& 18 &*& 18 &* \\
		13 & 23 & 24 & 24 & 20 & 20 & 20 &*& 20 &*& 20 &*& 20 &* \\
		14 & 25 & 26 & 26 & 22 & 22 & \textbf{21} &\textbf{*}& \textbf{21} &\textbf{*}& \textbf{21} &\textbf{*}& \textbf{21} &\textbf{*} \\
		15 & 27 & 28 & 28 & 24 & 24 & \textbf{23} & & \textbf{23} &\textbf{*}& \textbf{23} &\textbf{*}& \textbf{23} &\textbf{*} \\
		16 & 29 & 30 & 30 & 25 & 25 & 25 & & 25 &*& 25 &*& 25 &* \\
		17 & 31 & 32 & 32 & 27 & 27 & 27 & & 27 &*& 27 &*& 27 &* \\
		18 & 33 & 34 & 34 & 29 & 29 & 29 & & 29 &*& 29 &*& 29 &* \\
		19 & 35 & 36 & 36 & 31 & 31 & 31 & & 31 &*& 31 &*& 31 &* \\
		20 & 37 & 38 & 38 & 33 & 33 & \textbf{32} & & \textbf{32} & & \textbf{32} &\textbf{*}& \textbf{32} &\textbf{*} \\
		21 & 39 & 40 & 40 & 35 & 35 & \textbf{34} & & \textbf{34} & & \textbf{34} &\textbf{*}& \textbf{34} &\textbf{*} \\
		22 & 41 & 42 & 42 & 36 & 36 & 36 & & 36 & & 36 &*& 36 &* \\
		23 & 43 & 44 & 44 & 38 & 38 & 38 & & 38 & & 38 &*& 38 &* \\
		24 & 45 & 46 & 46 & 40 & 40 & 40 & & 40 & & 40 &*& 40 &* \\
		25 & 47 & 48 & 48 & 42 & 42 & 42 & & 42 & & 42 &*& 42 &* \\
		26 & 49 & 50 & 50 & 44 & 44 & \textbf{43} & & \textbf{43} & & \textbf{43} &\textbf{*}& \textbf{43} &\textbf{*} \\
		27 & 51 & 52 & 52 & 46 & 46 & 46 & & \textbf{45} & & \textbf{45} &\textbf{*}& \textbf{45} &\textbf{*} \\
		28 & 53 & 54 & 54 & 48 & 48 & \textbf{47} & & \textbf{47} & & \textbf{47} &\textbf{*}& \textbf{47} &\textbf{*} \\
		29 & 55 & 56 & 56 & 49 & 49 & 49 & & 49 & & 49 &*& 49 &* \\
		30 & 57 & 58 & 58 & 51 & 51 & 51 & & 51 & & 51 &*& 51 &* \\
		\midrule
		\multicolumn{6}{r}{\#New (over 28 instances)} & 8 & & 9 & & 9 & & 9 & \\
		\bottomrule
	\end{tabular}
    \end{table*}

	On paths, the same two outcomes seen on cycles recur, now sharpened by the corrected published values and the newly available CPLEX and Gurobi runs. At $n=6,10,14,15$, our certified optimum sits strictly below all three baselines. These four instances are genuine new results, not re-derivations of an already-known bound, since no prior source, formula or algorithm, ever reached them. At $n=20,21,26,27,28$, the certified optimum is strictly below the results of the algorithm proposed in~\cite{saraswathi2025algorithm} as well, and is backed by full certificates from CPLEX and Gurobi rather than only a SAT search that had timed out. Both ILP solvers certify optimality on all 28 tested instances in this range, matching the pattern already established on cycles. The Basic Encoding, included only for cross-validation, again falls short of the certified value at one instance, $n=27$ (46 instead of 45), consistent with the handful of similar one-unit misses already noted for cycles and for the larger path instances.

	\section{Conclusion}
	\label{sec:conclusion}
	
    We formulated the radio mean labeling problem as a combinatorial optimization problem and solved it to certified optimality using both integer linear programming and Boolean satisfiability, closing a gap left open by the purely heuristic, unverified upper-bound methods presented in the existing literature. 
    The Order SAT encoding, together with dedicated symmetry-breaking constraints for path and cycle graphs and an incremental search strategy, reduces the clause count from $O(n^4)$ to $O(n^3)$ (Table~\ref{tab:complexity}), making certified optimality reachable well beyond what the Basic Encoding or the incomplete ILP formulations of prior work can certify within a practical time budget.
    Across both graph families, CPLEX and Gurobi certify $rmn(G)$ for nearly every tested instance up to order 50 (Table~\ref{tab:solved-best-opt}). Comparing certified spans against the previous closed-forms, our results confirm that the cycle and path formulas of prior work are not tight, and the newly certified spans improve on the best previously computable bound, from any source, in both families.
    ILP backed by mature commercial solvers, currently certifies far more instances in practice, while the SAT encoding provides an independent, differently-implemented check on every value both methods reach, and the two agreeing throughout this study is itself part of the evidence that the reported spans are correct.

    Although our experiments target paths and cycles, neither the ILP model nor either SAT encoding relies on any property specific to these two families. All methods could be applied to any connected graph, and only the symmetry-breaking constraints of Section~\ref{subsec:sym} are family-specific, since they exploit each family's own automorphism group. 
    The certified results reported here for paths and cycles are best read as an evaluation on two families where an exact answer was previously most in demand, not as a limitation of the approach itself.

	% \section{\break Publication Principles}
	% Authors should consider the following points:
	
	% \begin{enumerate}
		% \item Technical papers submitted for publication must advance the state of knowledge and must cite relevant prior work.
		% \item The length of a submitted paper should be commensurate with the importance, or appropriate to the complexity, of the work. For example, an obvious extension of previously published work might not be appropriate for publication or might be adequately treated in just a few pages.
		% \item Authors must convince both peer reviewers and the editors of the scientific and technical merit of a paper; the standards of proof are higher when extraordinary or unexpected results are reported.
		% \item Because replication is required for scientific progress, papers submitted for publication must provide sufficient information to allow readers to perform similar experiments or calculations and
		% use the reported results. Although not everything need be disclosed, a paper
		% must contain new, useable, and fully described information. For example, a
		% specimen's chemical composition need not be reported if the main purpose of
		% a paper is to introduce a new measurement technique. Authors should expect
		% to be challenged by reviewers if the results are not supported by adequate
		% data and critical details.
		% \item Papers that describe ongoing work or announce the latest technical achievement, which are suitable for presentation at a professional conference, may not be appropriate for publication.
		% \end{enumerate}

%    \clearpage
    \appendices
    \section{Detailed results}%
    \label{appendix:full-tables}
    \FloatBarrier
    Table~\ref{tab:basic-cycle-path}  reports the Basic SAT encoding's results. 
    Tables~\ref{tab:sb-path} and~\ref{tab:sb-cycle} report the Order SAT encoding alongside CPLEX and Gurobi. 
    In all three tables, an asterisk (*) marks a certified-optimal (OPT) result, an unmarked entry timed out (TO), reporting only the best feasible bound found within the 900\,s budget. 
    
    In Table~\ref{tab:basic-cycle-path}, an underlined value marks an instance where the Basic SAT's own best-found bound differs from the certified optimum reported by CPLEX and Gurobi in Tables~\ref{tab:sb-path} and~\ref{tab:sb-cycle}. Every other value in every table, certified or not, agrees exactly. 
    In Tables~\ref{tab:sb-cycle} and~\ref{tab:sb-path}, the Order SAT, CPLEX, and Gurobi columns accordingly share a single $rmn$ value per row and differ only in \emph{Time}, reflecting how much faster or slower each method reaches that same span.
    
    \FloatBarrier
    \begin{table*}[t]
	\centering
	\tiny
	\caption{Basic SAT with symmetry breaking (SB) and without symmetry breaking (No-SB) on path graphs $P_n$ and cycle graphs $C_n$.}
	\label{tab:basic-cycle-path}
	\begin{minipage}{0.24\textwidth}
	\centering
	\begin{tabular}{r r@{}l r r@{}l r}
		\toprule
		\multirow{2}{*}{$P_n$} & \multicolumn{3}{c}{No-SB} & \multicolumn{3}{c}{SB} \\
		\cmidrule(lr){2-4} \cmidrule(lr){5-7}
		& \multicolumn{2}{c}{rmn} & Time (s) & \multicolumn{2}{c}{rmn} & Time (s) \\
		\midrule
		3  & 3  &*& 0.000   & 3  &*& 0.000   \\
		4  & 4  &*& 0.001   & 4  &*& 0.000   \\
		5  & 6  &*& 0.001   & 6  &*& 0.001   \\
		6  & 7  &*& 0.002   & 7  &*& 0.002   \\
		7  & 9  &*& 0.002   & 9  &*& 0.002   \\
		8  & 11 &*& 0.005   & 11 &*& 0.006   \\
		9  & 13 &*& 0.057   & 13 &*& 0.032   \\
		10 & 14 &*& 0.073   & 14 &*& 0.079   \\
		11 & 16 &*& 0.612   & 16 &*& 0.566   \\
		12 & 18 &*& 7.346   & 18 &*& 7.413   \\
		13 & 20 &*& 152.295 & 20 &*& 135.620 \\
		14 & 21 &*& 159.202 & 21 &*& 120.539 \\
		15 & 23 & & 0.024   & 23 & & 0.030   \\
		16 & 25 & & 0.032   & 25 & & 0.041   \\
		17 & 27 & & 0.039   & 27 & & 0.050   \\
		18 & 29 & & 0.066   & 29 & & 0.065   \\
		19 & 31 & & 0.069   & 31 & & 0.101   \\
		20 & 32 & & 2.371   & 32 & & 216.974 \\
		21 & 34 & & 0.286   & 34 & & 2.670   \\
		22 & 36 & & 0.136   & 36 & & 0.158   \\
		23 & 38 & & 0.173   & 38 & & 0.209   \\
		24 & 40 & & 0.224   & 40 & & 0.184   \\
		25 & 42 & & 0.207   & 42 & & 0.233   \\
		26 & 43 & & 219.105 & 43 & & 190.664 \\
		\bottomrule
	\end{tabular}
	\end{minipage}%
	\hfill
	\begin{minipage}{0.24\textwidth}
	\centering
	\begin{tabular}{r r@{}l r r@{}l r}
		\toprule
		\multirow{2}{*}{$P_n$} & \multicolumn{3}{c}{No-SB} & \multicolumn{3}{c}{SB} \\
		\cmidrule(lr){2-4} \cmidrule(lr){5-7}
		& \multicolumn{2}{c}{rmn} & Time (s) & \multicolumn{2}{c}{rmn} & Time (s) \\
		\midrule
		27 & 45 & & 13.712 & 46 & & 0.328   \\
		28 & 47 & & 9.344  & 47 & & 16.452  \\
		29 & 49 & & 43.409 & 49 & & 5.042   \\
		30 & 51 & & 3.478  & 51 & & 4.701   \\
		31 & 53 & & 28.194 & 53 & & 2.179   \\
		32 & 55 & & 0.590  & 55 & & 0.664   \\
		33 & 57 & & 0.692  & 57 & & 0.754   \\
		34 & \underline{59} & & 0.846  & \underline{59} & & 0.813   \\
		35 & \underline{61} & & 0.934  & 60 & & 14.081  \\
		36 & 62 & & 65.008 & 62 & & 795.611 \\
		37 & 64 & & 96.448 & 64 & & 6.448   \\
		38 & 66 & & 3.189  & 66 & & 6.975   \\
		39 & 68 & & 5.623  & 68 & & 11.618  \\
		40 & 70 & & 7.054  & 70 & & 175.544 \\
		41 & 72 & & 9.241  & 72 & & 72.006  \\
		42 & \underline{74} & & 19.079 & \underline{74} & & 4.281   \\
		43 & \underline{76} & & 11.122 & \underline{76} & & 7.198   \\
		44 & 77 & & 55.996 & 77 & & 48.906  \\
		45 & 79 & & 105.801& 79 & & 76.136  \\
		46 & 81 & & 277.497& 81 & & 15.332  \\
		47 & 83 & & 15.994 & 83 & & 26.041  \\
		48 & 85 & & 58.454 & 85 & & 15.378  \\
		49 & 87 & & 14.937 & 87 & & 20.763  \\
		50 & 89 & & 307.914& 89 & & 13.640  \\
		\bottomrule
	\end{tabular}
	\end{minipage}%
	\hfill
	\begin{minipage}{0.24\textwidth}
	\centering
	\begin{tabular}{r r@{}l r r@{}l r}
		\toprule
		\multirow{2}{*}{$C_n$} & \multicolumn{3}{c}{No-SB} & \multicolumn{3}{c}{SB} \\
		\cmidrule(lr){2-4} \cmidrule(lr){5-7}
		& \multicolumn{2}{c}{rmn} & Time (s) & \multicolumn{2}{c}{rmn} & Time (s) \\
		\midrule
		5  & 5  &*& 0.000   & 5  &*& 0.001   \\
		6  & 6  &*& 0.000   & 6  &*& 0.001   \\
		7  & 7  &*& 0.001   & 7  &*& 0.002   \\
		8  & 8  &*& 0.002   & 8  &*& 0.003   \\
		9  & 9  &*& 0.002   & 9  &*& 0.004   \\
		10 & 11 &*& 0.537   & 11 &*& 0.049   \\
		11 & 12 &*& 7.065   & 12 &*& 0.507   \\
		12 & 14 &*& 122.214 & 14 &*& 7.462   \\
		13 & 14 &*& 171.108 & 14 &*& 6.453   \\
		14 & 16 & & 0.090   & 16 &*& 216.603 \\
		15 & 17 & & 0.066   & 17 & & 0.083   \\
		16 & 19 & & 0.085   & 19 & & 0.064   \\
		17 & 20 & & 0.097   & 20 & & 0.033   \\
		18 & 21 & & 11.199  & 21 & & 3.049   \\
		19 & 22 & & 0.034   & 22 & & 0.212   \\
		20 & 24 & & 0.216   & 24 & & 0.274   \\
		21 & 25 & & 0.174   & 25 & & 0.173   \\
		22 & 27 & & 0.244   & 27 & & 0.162   \\
		23 & 28 & & 0.282   & 28 & & 0.124   \\
		24 & 30 & & 0.340   & 30 & & 0.510   \\
		25 & 30 & & 25.163  & 30 & & 283.757 \\
		26 & 32 & & 1.552   & 32 & & 3.111   \\
		27 & 33 & & 2.145   & 33 & & 48.984  \\
		\bottomrule
	\end{tabular}
	\end{minipage}%
	\hfill
	\begin{minipage}{0.24\textwidth}
	\centering
	\begin{tabular}{r r@{}l r r@{}l r}
		\toprule
		\multirow{2}{*}{$C_n$} & \multicolumn{3}{c}{No-SB} & \multicolumn{3}{c}{SB} \\
		\cmidrule(lr){2-4} \cmidrule(lr){5-7}
		& \multicolumn{2}{c}{rmn} & Time (s) & \multicolumn{2}{c}{rmn} & Time (s) \\
		\midrule
		28 & 35 & & 0.448   & 35 & & 1.027   \\
		29 & 36 & & 0.443   & 36 & & 4.734   \\
		30 & 38 & & 0.979   & 38 & & 1.328   \\
		31 & 39 & & 0.590   & 39 & & 1.128   \\
		32 & 40 & & 3.933   & \underline{41} & & 1.078   \\
		33 & \underline{42} & & 1.285   & 41 & & 163.668 \\
		34 & 43 & & 29.150  & 43 & & 13.303  \\
		35 & 44 & & 2.930   & 44 & & 4.468   \\
		36 & 46 & & 14.361  & 46 & & 32.891  \\
		37 & 47 & & 11.909  & 47 & & 4.665   \\
		38 & 49 & & 1.040   & 49 & & 1.520   \\
		39 & 50 & & 11.592  & 50 & & 2.363   \\
		40 & 52 & & 2.967   & 52 & & 12.066  \\
		41 & \underline{53} & & 2.151   & \underline{53} & & 2.008   \\
		42 & \underline{55} & & 1.057   & \underline{55} & & 1.637   \\
		43 & 55 & & 19.115  & \underline{56} & & 3.553   \\
		44 & \underline{58} & & 3.289   & 57 & & 8.383   \\
		45 & 58 & & 5.434   & 58 & & 13.269  \\
		46 & 60 & & 9.573   & 60 & & 58.829  \\
		47 & 61 & & 5.254   & 61 & & 80.419  \\
		48 & 63 & & 20.691  & 63 & & 12.378  \\
		49 & 64 & & 4.004   & 64 & & 221.338 \\
		50 & \underline{66} & & 2.055   & \underline{66} & & 6.654   \\
		\bottomrule
	\end{tabular}
	\end{minipage}
\end{table*}

\begin{table*}[h]
	\centering
	\tiny
	\caption{Symmetry breaking (SB) vs.\ no symmetry breaking (No-SB) applied to all methods, on path graphs $P_n$.}
	\label{tab:sb-path}
	\begin{minipage}{0.48\textwidth}
	\centering
	\begin{tabular}{r r r@{}l r@{}l r@{}l r@{}l r@{}l r@{}l}
		\toprule
		& & \multicolumn{4}{c}{Order SAT} & \multicolumn{4}{c}{CPLEX} & \multicolumn{4}{c}{Gurobi} \\
		\cmidrule(lr){3-6} \cmidrule(lr){7-10} \cmidrule(lr){11-14}
		$n$ & rmn & \multicolumn{2}{c}{No-SB} & \multicolumn{2}{c}{SB} & \multicolumn{2}{c}{No-SB} & \multicolumn{2}{c}{SB} & \multicolumn{2}{c}{No-SB} & \multicolumn{2}{c}{SB} \\
		\midrule
		3  & 3  & 0.054   &*& 0.000   &*& 0.325  &*& 0.159  &*& 0.143  &*& 0.060  &* \\
		4  & 4  & 0.043   &*& 0.000   &*& 0.148  &*& 0.178  &*& 0.066  &*& 0.055  &* \\
		5  & 6  & 0.036   &*& 0.001   &*& 0.166  &*& 0.182  &*& 0.068  &*& 0.066  &* \\
		6  & 7  & 0.037   &*& 0.002   &*& 0.147  &*& 0.219  &*& 0.092  &*& 0.062  &* \\
		7  & 9  & 0.038   &*& 0.002   &*& 0.158  &*& 0.192  &*& 0.085  &*& 0.070  &* \\
		8  & 11 & 0.037   &*& 0.004   &*& 0.209  &*& 0.229  &*& 0.083  &*& 0.078  &* \\
		9  & 13 & 0.048   &*& 0.011   &*& 0.187  &*& 0.284  &*& 0.095  &*& 0.108  &* \\
		10 & 14 & 0.052   &*& 0.016   &*& 0.221  &*& 0.253  &*& 0.126  &*& 0.147  &* \\
		11 & 16 & 0.073   &*& 0.049   &*& 0.227  &*& 0.343  &*& 0.163  &*& 0.168  &* \\
		12 & 18 & 0.170   &*& 0.123   &*& 0.273  &*& 0.334  &*& 0.248  &*& 0.242  &* \\
		13 & 20 & 0.579   &*& 0.414   &*& 0.296  &*& 0.401  &*& 0.301  &*& 0.311  &* \\
		14 & 21 & 0.848   &*& 0.691   &*& 0.433  &*& 0.565  &*& 0.418  &*& 0.455  &* \\
		15 & 23 & 2.971   &*& 2.190   &*& 0.515  &*& 0.635  &*& 0.633  &*& 1.128  &* \\
		16 & 25 & 13.504  &*& 11.934  &*& 0.652  &*& 0.733  &*& 0.732  &*& 1.071  &* \\
		17 & 27 & 81.768  &*& 45.721  &*& 0.707  &*& 0.932  &*& 1.166  &*& 1.205  &* \\
		18 & 29 & 608.038 &*& 297.963 &*& 1.035  &*& 1.295  &*& 1.441  &*& 1.659  &* \\
		19 & 31 & 0.014   & & 916.767 &*& 2.038  &*& 3.095  &*& 1.754  &*& 2.257  &* \\
		20 & 32 & 0.020   & & 0.467   & & 1.357  &*& 1.717  &*& 2.118  &*& 2.728  &* \\
		21 & 34 & 0.042   & & 0.457   & & 1.570  &*& 2.076  &*& 1.979  &*& 2.710  &* \\
		22 & 36 & 0.024   & & 0.306   & & 1.825  &*& 2.570  &*& 2.291  &*& 3.428  &* \\
		23 & 38 & 0.022   & & 0.345   & & 3.557  &*& 3.056  &*& 2.825  &*& 3.437  &* \\
		24 & 40 & 0.027   & & 0.408   & & 4.287  &*& 3.800  &*& 3.724  &*& 4.564  &* \\
		25 & 42 & 0.027   & & 0.489   & & 5.652  &*& 5.769  &*& 4.858  &*& 5.131  &* \\
		26 & 43 & 23.314  & & 14.604  & & 12.624 &*& 8.481  &*& 6.400  &*& 5.602  &* \\
		\bottomrule
	\end{tabular}
	\end{minipage}%
	\hfill
	\begin{minipage}{0.48\textwidth}
	\centering
	\begin{tabular}{r r r@{}l r@{}l r@{}l r@{}l r@{}l r@{}l}
		\toprule
		& & \multicolumn{4}{c}{Order SAT} & \multicolumn{4}{c}{CPLEX} & \multicolumn{4}{c}{Gurobi} \\
		\cmidrule(lr){3-6} \cmidrule(lr){7-10} \cmidrule(lr){11-14}
		$n$ & rmn & \multicolumn{2}{c}{No-SB} & \multicolumn{2}{c}{SB} & \multicolumn{2}{c}{No-SB} & \multicolumn{2}{c}{SB} & \multicolumn{2}{c}{No-SB} & \multicolumn{2}{c}{SB} \\
		\midrule
		27 & 45 & 0.914   & & 8.002   & & 16.648  &*& 17.104  &*& 9.088   &*& 7.285   &* \\
		28 & 47 & 0.075   & & 1.100   & & 21.655  &*& 25.221  &*& 7.277   &*& 7.045   &* \\
		29 & 49 & 0.063   & & 1.456   & & 29.369  &*& 28.822  &*& 13.665  &*& 13.076  &* \\
		30 & 51 & 0.066   & & 1.201   & & 38.938  &*& 41.360  &*& 15.402  &*& 19.102  &* \\
		31 & 53 & 0.057   & & 0.053   & & 38.351  &*& 42.225  &*& 17.311  &*& 20.066  &* \\
		32 & 55 & 0.062   & & 0.057   & & 55.806  &*& 71.445  &*& 18.074  &*& 38.154  &* \\
		33 & 57 & 0.076   & & 0.060   & & 72.412  &*& 81.832  &*& 43.906  &*& 47.498  &* \\
		34 & 58 & 144.915 & & 29.547  & & 122.895 &*& 113.236 &*& 85.221  &*& 43.385  &* \\
		35 & 60 & 19.230  & & 5.028   & & 144.354 &*& 155.214 &*& 69.295  &*& 39.693  &* \\
		36 & 62 & 1.945   & & 4.751   & & 186.141 &*& 140.496 &*& 30.985  &*& 92.824  &* \\
		37 & 64 & 0.717   & & 0.240   & & 146.141 &*& 275.031 &*& 97.953  &*& 53.344  &* \\
		38 & 66 & 0.134   & & 0.158   & & 201.318 &*& 247.932 &*& 82.041  &*& 64.164  &* \\
		39 & 68 & 0.182   & & 0.144   & & 297.107 &*& 322.199 &*& 206.835 &*& 223.861 &* \\
		40 & 70 & 0.134   & & 0.141   & & 443.993 &*& 436.195 &*& 155.489 &*& 65.349  &* \\
		41 & 72 & 0.132   & & 0.144   & & 460.454 &*& 567.970 &*& 230.336 &*& 291.140 &* \\
		42 & 73 & 522.561 & & 0.136   & & 788.331 &*& 635.548 &*& 250.130 &*& 196.977 &* \\
		43 & 75 & 74.191  & & 19.298  & & 851.151 &*& 830.531 & & 175.728 &*& 208.800 &* \\
		44 & 77 & 10.600  & & 89.472  & & 831.934 &*& OOM     & & 173.570 &*& 295.356 &* \\
		45 & 79 & 26.253  & & 15.178  & & OOM     & & OOM     & & 639.597 &*& 580.650 &* \\
		46 & 81 & 10.396  & & 0.286   & & OOM     & & OOM     & & 113.156 &*& 87.150  &* \\
		47 & 83 & 0.932   & & 0.233   & & OOM     & & OOM     & & 100.290 &*& 90.989  &* \\
		48 & 85 & 3.690   & & 2.699   & & OOM     & & OOM     & & 140.743 &*& 116.171 &* \\
		49 & 87 & 0.217   & & 0.325   & & OOM     & & OOM     & & 153.724 &*& 222.683 &* \\
		50 & 89 & 0.239   & & 11.841  & & OOM     & & OOM     & & 246.227 &*& 202.083 &* \\
		\bottomrule
	\end{tabular}
	\end{minipage}
\end{table*}

\begin{table*}[h]
	\centering
	\tiny
	\caption{Symmetry breaking (SB) vs.\ no symmetry breaking (No-SB), all three methods, on cycle graphs $C_n$, $n=5$ through $50$.}
	\label{tab:sb-cycle}
	\begin{minipage}{0.48\textwidth}
	\centering
	\begin{tabular}{r r r@{}l r@{}l r@{}l r@{}l r@{}l r@{}l}
		\toprule
		& & \multicolumn{4}{c}{Order SAT} & \multicolumn{4}{c}{CPLEX} & \multicolumn{4}{c}{Gurobi} \\
		\cmidrule(lr){3-6} \cmidrule(lr){7-10} \cmidrule(lr){11-14}
		$n$ & rmn & \multicolumn{2}{c}{No-SB} & \multicolumn{2}{c}{SB} & \multicolumn{2}{c}{No-SB} & \multicolumn{2}{c}{SB} & \multicolumn{2}{c}{No-SB} & \multicolumn{2}{c}{SB} \\
		\midrule
		5  & 5  & 0.061   &*& 0.037   &*& 0.148  &*& 0.156  &*& 0.057  &*& 0.062  &* \\
		6  & 6  & 0.039   &*& 0.036   &*& 0.219  &*& 0.156  &*& 0.050  &*& 0.056  &* \\
		7  & 7  & 0.040   &*& 0.035   &*& 0.167  &*& 0.173  &*& 0.062  &*& 0.064  &* \\
		8  & 8  & 0.037   &*& 0.036   &*& 0.163  &*& 0.173  &*& 0.060  &*& 0.085  &* \\
		9  & 9  & 0.037   &*& 0.037   &*& 0.143  &*& 0.223  &*& 0.059  &*& 0.073  &* \\
		10 & 11 & 0.063   &*& 0.037   &*& 0.158  &*& 0.201  &*& 0.072  &*& 0.101  &* \\
		11 & 12 & 0.148   &*& 0.045   &*& 0.205  &*& 0.197  &*& 0.084  &*& 0.099  &* \\
		12 & 14 & 0.382   &*& 0.073   &*& 0.194  &*& 0.268  &*& 0.105  &*& 0.108  &* \\
		13 & 14 & 0.496   &*& 0.053   &*& 0.272  &*& 0.251  &*& 0.102  &*& 0.108  &* \\
		14 & 16 & 2.829   &*& 0.169   &*& 0.215  &*& 0.282  &*& 0.148  &*& 0.125  &* \\
		15 & 17 & 8.109   &*& 0.622   &*& 0.194  &*& 0.263  &*& 0.131  &*& 0.126  &* \\
		16 & 19 & 30.376  &*& 1.851   &*& 0.381  &*& 0.295  &*& 0.181  &*& 0.222  &* \\
		17 & 20 & 224.214 &*& 10.673  &*& 0.381  &*& 0.343  &*& 0.211  &*& 0.259  &* \\
		18 & 21 & 249.044 &*& 9.492   &*& 0.402  &*& 0.373  &*& 0.331  &*& 0.294  &* \\
		19 & 22 & 0.011   & & 100.070 &*& 0.470  &*& 0.394  &*& 0.433  &*& 0.302  &* \\
		20 & 24 & 0.013   & & 284.851 &*& 0.480  &*& 0.648  &*& 0.430  &*& 0.585  &* \\
		21 & 25 & 0.018   & & 0.018   & & 0.466  &*& 0.658  &*& 0.384  &*& 0.447  &* \\
		22 & 27 & 0.018   & & 0.022   & & 0.584  &*& 0.557  &*& 0.572  &*& 0.911  &* \\
		23 & 28 & 0.018   & & 0.026   & & 0.702  &*& 0.618  &*& 0.627  &*& 1.070  &* \\
		24 & 30 & 0.017   & & 0.027   & & 1.194  &*& 0.841  &*& 1.136  &*& 1.298  &* \\
		25 & 30 & 0.057   & & 0.072   & & 1.062  &*& 0.692  &*& 1.342  &*& 1.387  &* \\
		26 & 32 & 0.027   & & 0.047   & & 1.212  &*& 0.933  &*& 1.726  &*& 1.922  &* \\
		27 & 33 & 0.024   & & 0.062   & & 1.114  &*& 0.797  &*& 1.724  &*& 2.172  &* \\
		\bottomrule
	\end{tabular}
	\end{minipage}%
	\hfill
	\begin{minipage}{0.48\textwidth}
	\centering
	\begin{tabular}{r r r@{}l r@{}l r@{}l r@{}l r@{}l r@{}l}
		\toprule
		& & \multicolumn{4}{c}{Order SAT} & \multicolumn{4}{c}{CPLEX} & \multicolumn{4}{c}{Gurobi} \\
		\cmidrule(lr){3-6} \cmidrule(lr){7-10} \cmidrule(lr){11-14}
		$n$ & rmn & \multicolumn{2}{c}{No-SB} & \multicolumn{2}{c}{SB} & \multicolumn{2}{c}{No-SB} & \multicolumn{2}{c}{SB} & \multicolumn{2}{c}{No-SB} & \multicolumn{2}{c}{SB} \\
		\midrule
		28 & 35 & 0.033 & & 0.046  & & 1.248  &*& 0.901  &*& 2.887  &*& 3.028  &* \\
		29 & 36 & 0.036 & & 0.043  & & 1.355  &*& 1.251  &*& 2.420  &*& 2.778  &* \\
		30 & 38 & 0.039 & & 0.048  & & 2.005  &*& 1.132  &*& 3.126  &*& 3.712  &* \\
		31 & 39 & 0.041 & & 0.061  & & 1.606  &*& 1.310  &*& 3.662  &*& 4.247  &* \\
		32 & 40 & 0.071 & & 5.918  & & 2.546  &*& 1.936  &*& 4.783  &*& 3.077  &* \\
		33 & 41 & 0.056 & & 0.552  & & 2.388  &*& 2.051  &*& 5.314  &*& 3.820  &* \\
		34 & 43 & 0.048 & & 0.080  & & 3.090  &*& 1.935  &*& 4.696  &*& 4.196  &* \\
		35 & 44 & 0.059 & & 0.099  & & 3.654  &*& 3.020  &*& 5.710  &*& 5.231  &* \\
		36 & 46 & 0.057 & & 0.088  & & 3.451  &*& 2.138  &*& 8.438  &*& 5.128  &* \\
		37 & 47 & 0.062 & & 0.111  & & 3.936  &*& 3.358  &*& 8.137  &*& 5.639  &* \\
		38 & 49 & 0.073 & & 0.117  & & 4.123  &*& 2.142  &*& 9.779  &*& 6.810  &* \\
		39 & 50 & 0.071 & & 0.125  & & 3.867  &*& 3.269  &*& 11.021 &*& 7.128  &* \\
		40 & 52 & 0.110 & & 0.222  & & 4.759  &*& 4.671  &*& 12.499 &*& 9.844  &* \\
		41 & 52 & 0.121 & & 26.419 & & 4.862  &*& 4.055  &*& 13.190 &*& 10.793 &* \\
		42 & 54 & 0.129 & & 1.083  & & 5.567  &*& 5.978  &*& 16.902 &*& 14.229 &* \\
		43 & 55 & 0.113 & & 1.160  & & 5.670  &*& 3.778  &*& 18.950 &*& 15.223 &* \\
		44 & 57 & 0.111 & & 0.877  & & 6.131  &*& 4.826  &*& 21.294 &*& 20.700 &* \\
		45 & 58 & 0.121 & & 0.322  & & 6.791  &*& 4.944  &*& 23.546 &*& 21.111 &* \\
		46 & 60 & 0.136 & & 0.311  & & 9.381  &*& 4.995  &*& 28.187 &*& 25.808 &* \\
		47 & 61 & 0.152 & & 0.400  & & 7.162  &*& 6.214  &*& 24.943 &*& 28.612 &* \\
		48 & 63 & 0.158 & & 0.236  & & 12.616 &*& 6.040  &*& 42.506 &*& 36.912 &* \\
		49 & 64 & 0.153 & & 0.346  & & 9.540  &*& 11.069 &*& 38.143 &*& 36.265 &* \\
		50 & 65 & 0.208 & & 93.713 & & 11.148 &*& 9.463  &*& 49.601 &*& 43.355 &* \\
		\bottomrule
	\end{tabular}
	\end{minipage}
    \end{table*}
    
    \FloatBarrier

    \newpage
    \FloatBarrier
    \section{Analysis of prior ILP formulations}
    \label{appendix:ilp-analysis}
    \balance
    This appendix analyzes the two prior ILP formulations discussed in Related Work, independently of the correctness issues already raised there.  
    Let $V(G)=\{v_1,\ldots,v_n\}$, let $D=[d_{ij}]$ be the distance matrix of $G$, and let $x_i$ be the label assigned to $v_i$. The ILP from~\cite{badr2020integer}, is stated as
    \begin{align*}
	   \min \quad & F = x_1 + x_2 + \cdots + x_n \\
	   \text{s.t.} \quad & x_i + x_j \ge \mathrm{diam}(G) + 1 - d(v_i,v_j), \nonumber \\
	   & \hspace{4em} 1 \le i < j \le n, \\
	   & x_i \in \{0,1\}, \qquad 1 \le i \le n.
    \end{align*}
    Three issues follow directly from this formulation. 
    Firstly, $F$ minimizes the sum of labels, whereas $rmn(G)$ is defined as the minimum span, $\max_i x_i$. These are different objectives, since a solution can have small $F$ while still containing one very large label, or large $F$ while every label is close to the minimum possible span, so a model that minimizes $F$ does not correspond to the stated problem independently of the two issues that follow. 
    Secondly, constraining $x_i\in\{0,1\}$ is also incompatible with assigning arbitrary natural-number labels, which $rmn(G)$ requires for graphs of any nontrivial order. 
    Finally, no constraint forces $x_i\neq x_j$ for any pair of vertices, so whenever the radio-mean constraint for a pair $(v_i,v_j)$ is already satisfied by the diameter term alone, most commonly when $d(v_i,v_j)$ is large, two vertices may legally share a label.
    The last issue is realized by the formulation's own published output. 
    For $C_7$, the labeling reported in~\cite{badr2020integer} assigns the same value to two distinct vertices, so it is not injective and therefore does not satisfy Definition~1 at all, independently of whether its span is minimal.
    The function $h$ it defines is not a radio mean labeling of $C_7$ in the first place. For $C_n$ with $n\equiv0\pmod4$, the same labeling violates condition~\ref{eq:radio-mean-condition} directly at the vertex pair $(v_{n-1},v_n)$, so the reported value is not even a valid upper bound on $rmn(C_n)$ for these $n$, let alone the exact value the paper claims. 
   
    The ILP from~\cite{saraswathi2025algorithm}, retains the vertex-label variables $x_i$ and is stated as
    \begin{align*}
	       \min \quad & L = x_1 + x_2 + \cdots + x_n \\
	       \text{s.t.} \quad & x_i + x_j \ge 2\big(\mathrm{diam}(G) - d(v_i,v_j)\big) + 2, \nonumber \\
	       & \hspace{4em} 1 \le i < j \le n, \\
	       & x_i > x_j, \qquad 1 \le i < j \le n, \\
	       & x_i \ge 1,\ x_i \in \mathbb{Z}^+, \qquad 1 \le i \le n.
    \end{align*}
    This model repairs the two structural issues of the previous one. 
    The strict order constraint $x_i > x_j$ for every $i<j$ guarantees $x_i\neq x_j$ for all pairs, repairing the missing injectivity constraint. In addition, it also fixes a total order on the labels consistent with the vertex indexing. Restricting $x_i$ to positive integers, rather than $\{0,1\}$, repairs the domain issue.
    However, two further issues remain regardless of these repairs. First, $L$ is the same sum-of-labels objective, not the span $\max_i x_i$ that $rmn(G)$ requires, and neither the injectivity nor the domain repair addresses this, since the choice of objective is independent of both.
    Second, the radio-mean constraint may be one unit too strict. 
    The constraint is equivalent to $x_i+x_j\ge2R$, while the original ceiling condition $\lceil (x_i+x_j)/2\rceil \ge R$ is satisfied already at $x_i+x_j \ge 2R-1$, so if $x_i+x_j=2R-1$ is achievable, this labeling is feasible under the true radio-mean condition but excluded by the stated constraint, which could force the ILP to report a span strictly larger than the true $rmn(G)$ on some instances.

    \section*{Acknowledgment}
    This work has been supported by VNU University of Engineering and Technology under project number CN26.01.
%    \section*{Data availability}
%    The source code and experimental data used in this study are openly available on GitHub at: \url{https://github.com/24020106NguyenTungDuong/RMLP-public}.
	\bibliographystyle{IEEEtran}
    \IEEEtriggeratref{40}
	\bibliography{ref}
	\newpage
    \begin{IEEEbiography}[{\includegraphics[width=1in,height=1.25in,clip,keepaspectratio]{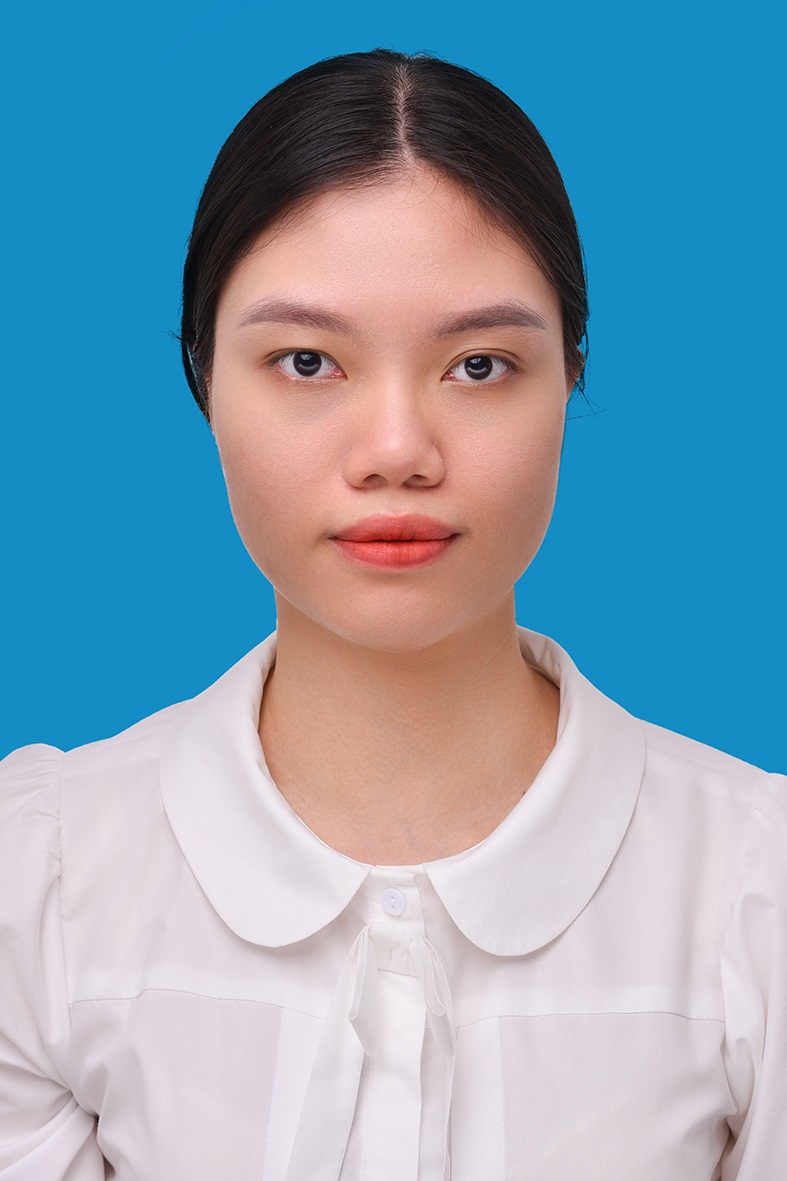}}]{Huong Vu Thanh}  
	   received the B.Sc. degree in Mathematics from the University of Science, Vietnam National University, Hanoi, Vietnam, in 2019. She received the M.Sc. degree in Applied Mathematics from the University of Science, Vietnam National University, and the M.Sc. degree in Information Technology from Vietnam Maritime University, both in 2024. She is currently pursuing the Ph.D. degree in Computer Science with the University of Engineering and Technology, Vietnam National University, Hanoi, Vietnam. Her research interests include optimization and combinatorial optimization.
	\end{IEEEbiography}
	\begin{IEEEbiography}[{\includegraphics[width=1in,height=1.25in,clip,keepaspectratio]{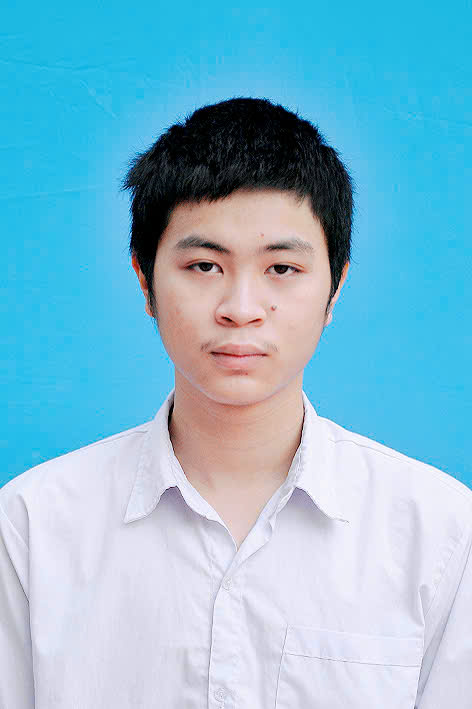}}]{Duong Nguyen Tung} 
    has been pursuing the B.Sc. degree in Information Technology with the University of Engineering and Technology, Vietnam National University, Hanoi, Vietnam, since 2024. His research interests include Boolean satisfiability, combinatorial optimization, graph algorithms, and mathematical optimization. His current research focuses on applying SAT-based methods to graph-labeling problems.
	\end{IEEEbiography}
    \begin{IEEEbiography}[{\includegraphics[width=1in,height=1.25in,clip,keepaspectratio]{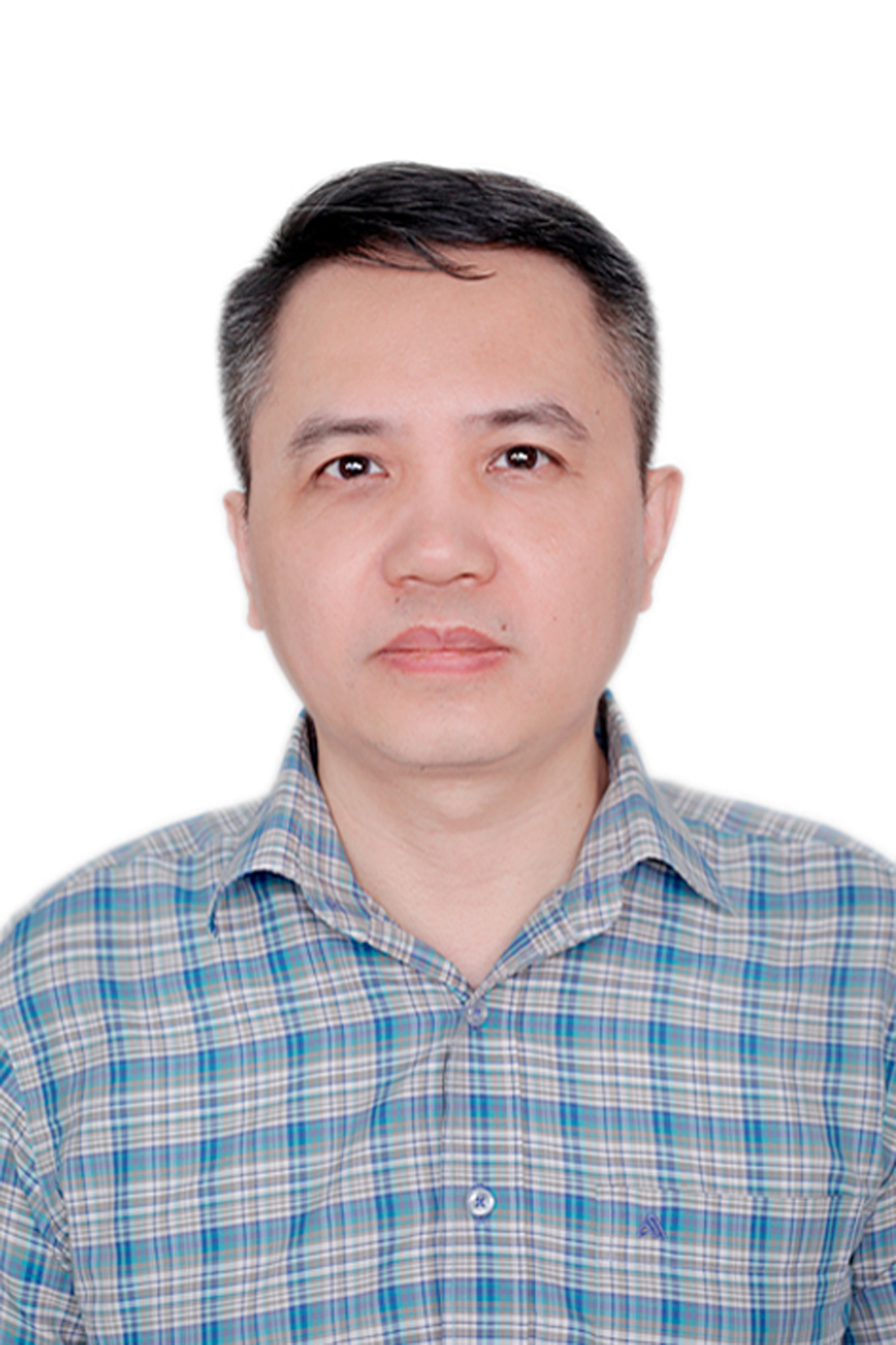}}]{Thuan Truong Ninh}
		received the Bachelor in Maths and Informatics from VNU University of Sciences (HUS), Hanoi, Vietnam in 1999, Master in Computer Sciences from L’Institut de la Francophonie d’Informatique (IFI), Hanoi, Vietnam in 2002 and Ph.D. degrees in Computer Sciences from University de Lorraine, France in 2006. In 2012, he was appointed as an Associate Professor in Information Technology at Vietnam National University, Hanoi (VNU). His current research interests include Formal Methods, Software Verification and Software Security.
	\end{IEEEbiography}
   	\begin{IEEEbiography}[{\includegraphics[width=1in,height=1.25in,clip,keepaspectratio]{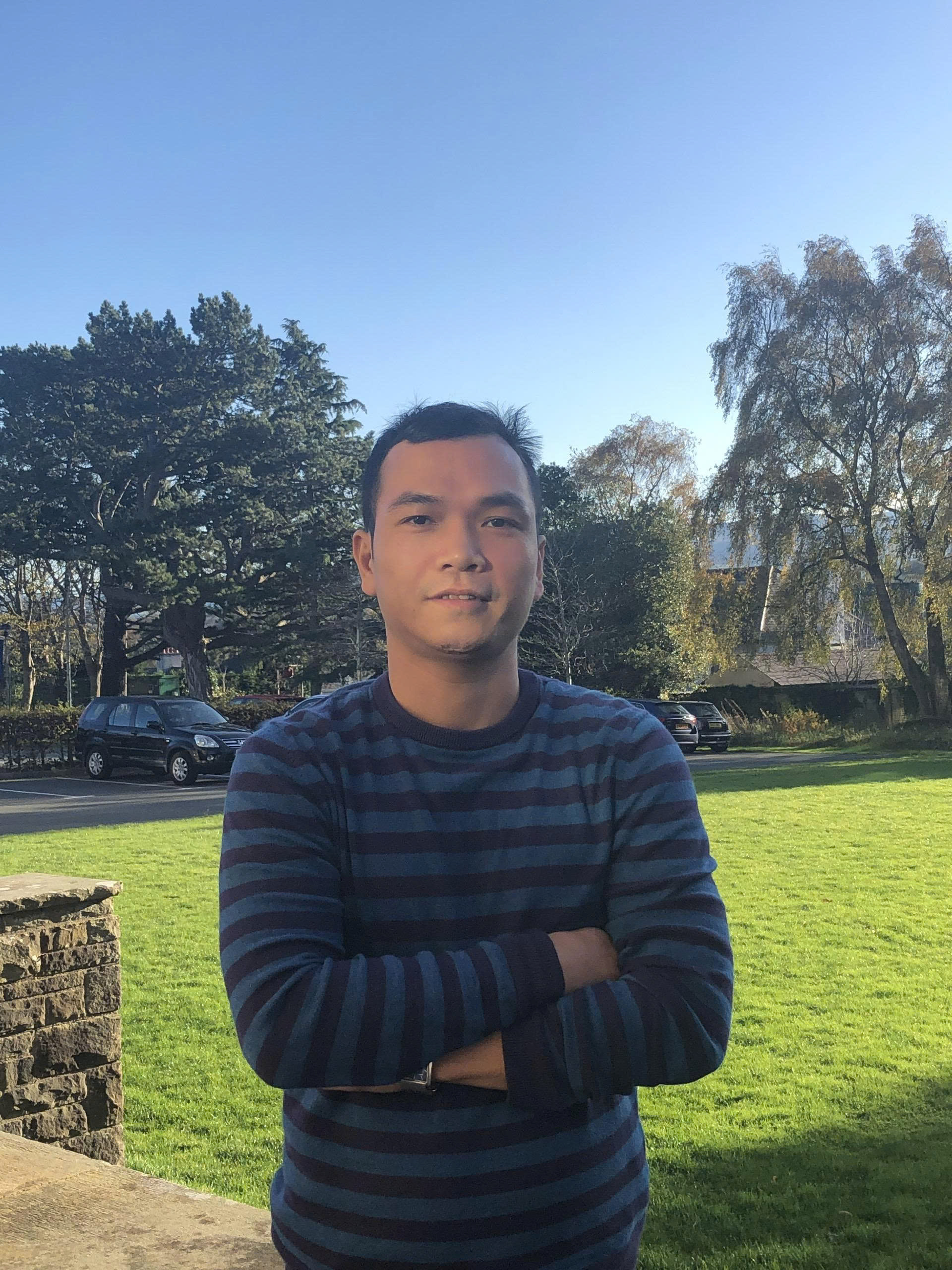}}]{Khanh To Van}
		received the B.Sc. and M.Sc. degrees from the University of Engineering and Technology, Vietnam National University, Hanoi, Vietnam, in 2004 and 2007, respectively. He earned the Ph.D. degree in Information Science from the Japan Advanced Institute of Science and Technology (JAIST), Ishikawa, Japan, in 2013, where his doctoral research focused on SAT and SMT solving. His research interests include formal methods in software engineering and the development of efficient logical encodings for combinatorial optimization and operations research problems, with a particular emphasis on SAT solving.
	\end{IEEEbiography}
    \balance
	\EOD
	
\end{document}